\documentclass[a4paper,10pt,fleqn]{article}

\usepackage[utf8]{inputenc}

\usepackage{graphicx}
\usepackage{amsmath,amssymb}

\usepackage[T1]{fontenc}
\usepackage{stix}

\usepackage[a4paper,textwidth=165mm,vmargin=25mm]{geometry}

\usepackage{bm}
\usepackage{mathtools}

\usepackage{booktabs}
\usepackage{array}
\usepackage{xcolor}
\usepackage{tikz}
\usepackage{siunitx}
\usepackage{subcaption}

\usepackage[authoryear]{natbib}

\usepackage{authblk}

\usepackage[hidelinks]{hyperref}
\usepackage{orcidlink}

\usepackage[acronym,nomain,toc]{glossaries}
\glsdisablehyper

\newacronym{cdf}{CDF}{Cumulative Distribution Function}
\newacronym{cv}{CV}{Coefficient of Variation}
\newacronym[longplural={degrees of freedom}]{dof}{DOF}{degree of freedom}
\newacronym{evp}{EVP}{Eigenvalue Problem}
\newacronym{fe}{FE}{Finite Element}
\newacronym{gp}{GP}{Gaussian Process}
\newacronym{iqr}{IQR}{Interquartile Range}
\newacronym{pit}{PIT}{Probability Integral Transform}
\newacronym{its}{ITS}{Inverse Transform Sampling}
\newacronym{kl}{KL}{Karhunen--Lo\`eve}
\newacronym{ssi}{SSI}{Subspace-Based System Identification}
\newacronym{koh}{KOH}{Kennedy--O'Hagan}
\newacronym{mac}{MAC}{Modal Assurance Criterion}
\newacronym{map}{MAP}{Maximum a Posteriori}
\newacronym{mcmc}{MCMC}{Markov chain Monte Carlo}
\newacronym{mfe}{MFE}{Model-Form Error}
\newacronym{mle}{MLE}{Maximum-Likelihood Estimator}
\newacronym{tv}{TV}{Total Variation}
\newacronym{grf}{GRF}{Gaussian Random Field}
\newacronym[ plural={QoIs},
  longplural={Quantities Of Interest}]{qoi}{QoI}{Quantity Of Interest}
\newacronym{hdi}{HDI}{Highest Density Interval}
\newacronym{shm}{SHM}{Structural Health Monitoring}

\usepackage[capitalise,noabbrev]{cleveref}

\newcommand{\N}{\mathcal{N}}                        %
\newcommand{\Lognormal}{\mathrm{Lognormal}}
\newcommand{\Uniform}{\mathrm{U}}
\newcommand{\E}{\mathbb{E}}                         %
\newcommand{\R}{\mathbb{R}}
\newcommand{\pos}{\mathbf{x}}                        %
\newcommand{\data}{\mathbf{d}}                       %
\newcommand{\given}{\,\vert\,}

\newcommand{\nobs}{N}                                %

\newcommand{\Kmat}{\mathbf{K}}                       %
\newcommand{\Mmat}{\mathbf{M}}                       %
\newcommand{\eigfreq}{f}                             %
\newcommand{\eigfreqj}{\eigfreq_j}
\newcommand{\angfreqj}{\omega_j}                     %
\newcommand{\nmodes}{n_m}                            %
\newcommand{\modeshape}{\bm{\phi}_j}                 %
\newcommand{\dataphi}{\hat{\bm{\phi}}_j}             %
\newcommand{\datafreq}{\hat{\eigfreq}_j}             %
\newcommand{\nfe}{n_h}                               %
\newcommand{\Hobs}{\mathbf{H}}                       %

\newcommand{\Efield}{E(\pos)}                        %
\newcommand{\Eprime}{E'}                             %
\newcommand{\muEp}{\mu_{\Eprime}}                    %
\newcommand{\mulnEp}{\mu_{\ln \Eprime}}
\newcommand{\siglnEp}{\sigma_{\ln \Eprime}}          %

\newcommand{\rfg}{g(\pos)}                            %
\newcommand{\xivec}{\boldsymbol{\xi}}                 %
\newcommand{\rfgp}{g(\pos;\xivec)}                    %
\newcommand{\rff}{\exp\!\left(\rfgp\right)}              %
\newcommand{\rfmean}{\mu(\pos)}                       %
\newcommand{\klval}{\lambda_k}                        %
\newcommand{\klfun}{\psi_k(\pos)}                     %
\newcommand{\xikl}{\xi_k}                             %
\newcommand{\nxi}{n_\xi}                              %

\newcommand{\zetavec}{\bm{\zeta}}                     %
\newcommand{\rfhp}{h(\pos;\zetavec)}                   %
\newcommand{\klvalh}{\nu_k}                           %
\newcommand{\klfunh}{\chi_k(\pos)}                    %
\newcommand{\zetakl}{\zeta_k}                         %
\newcommand{\nzeta}{n_\zeta}                          %

\newcommand{\lik}{\mathcal{L}}
\newcommand{\mufj}{\mu_{\eigfreq,j}}                  %
\newcommand{\sigf}{\sigma_{\eigfreq}}                  %
\newcommand{\sigphij}{\sigma_{\phi,j}}               %
\newcommand{\sigphinoise}{\sigma_\phi}
\newcommand{\ndof}{n_d}                               %
\newcommand{\gammaj}{\gamma_j}                        %
\newcommand{\resj}{\mathbf{e}_j}                      %
\newcommand{\thetavec}{\bm{\theta}}                   
\newcommand{\prior}{\pi(\thetavec)}
\newcommand{\post}{p(\thetavec \given \data)}

\newcommand{\model}{\mathcal{M}}                      %
\newcommand{\mfevec}{\bm{\delta}}                     %
\newcommand{\noisevec}{\bm{\eta}}                     %
\newcommand{\mulneps}{\mu_{\ln \varepsilon}}          %
\newcommand{\siglneps}{\sigma_{\ln \varepsilon}}      %
\newcommand{\thetaemb}{\thetavec_{e}}                 %
\newcommand{\thetadet}{\thetavec_{r}}                 %
\newcommand{\hypvec}{\bm{\kappa}}                     %
\newcommand{\thetaaug}{\tilde{\bm{\theta}}}           %

\newcommand{\Eic}{E_\mathrm{ic}}
\newcommand{\dic}{d_\mathrm{ic}}                          %
\newcommand{\thetavecic}{\bm{\theta}_{\mathrm{ic}}}       %
\newcommand{\thetavecice}{\tilde{\bm{\theta}}_{\mathrm{ic}}}       %

\newcommand{\Eric}{E_\mathrm{ric}}
\newcommand{\thetavecric}{\bm{\theta}_{\mathrm{ric}}}   %

\newcommand{\cfgIC}{\textsf{IC}}      %
\newcommand{\cfgICE}{\textsf{IC-E}}   %
\newcommand{\cfgRIC}{\textsf{RIC}}    %

\newcommand{\fdataref}{\mathcal{D}_{\text{ref}}}       %
\newcommand{\sdataref}{\mathcal{D}^{\text{s}}_{\text{ref}}}       %

\begin{document}

\title{Accounting for Model-Form Uncertainty in Damage Identification Using Experimental Modal Data}

\renewcommand\Affilfont{\small}

\author[1,2]{Divyansh~Tyagi\,\orcidlink{0009-0005-2483-3589}\thanks{Corresponding author: \href{mailto:divyansh.tyagi@bam.de}{divyansh.tyagi@bam.de}}}
\author[3]{Paul~Winkler}
\author[4]{Volkmar~Zabel}
\author[5]{Martin~Weiser}
\author[2]{Phaedon-Stelios~Koutsourelakis}
\author[1]{Jörg~F.~Unger\,\orcidlink{0000-0003-0035-0951}}

\affil[1]{7.7 Modeling and Simulation, Bundesanstalt für Materialforschung und -prüfung, Berlin, Germany}
\affil[2]{School of Engineering and Design, Technical University of Munich, Munich, Germany}
\affil[3]{Institute of Structural Mechanics, Bauhaus-Universität Weimar, Weimar, Germany}
\affil[4]{Chair of Structural Analysis and Structural Dynamics, Universität Rostock, Rostock, Germany}
\affil[5]{Department of Modeling and Simulation of Complex Processes, Zuse-Institut Berlin, Berlin, Germany}

\date{}

\maketitle

\begin{abstract}
Simulation models of civil structures can predict structural responses. However, simplifying assumptions made during model development can introduce systematic errors, known as model-form error or model discrepancy. Bayesian inference that neglects such errors can lead to biased parameter estimates and overconfident, inaccurate predictions. Improving the model form is often infeasible. Nevertheless, accounting for model-form error is essential for reliable uncertainty quantification of the predicted quantities of interest. Embedding model-form uncertainty in the model parameters by treating them as random variables achieves this. In this study, we investigate damage identification using experimental modal data from a progressively damaged reinforced concrete wall. We attribute model-form error to the global stiffness parameter of the model, while representing the spatially heterogeneous Young's modulus as a random field using a truncated~\acrlong{kl}-expansion. This allows local stiffness variations to be inferred from the data while accounting for uncertainty in the global stiffness parameter. We demonstrate how the embedded model-form uncertainty approach propagates this uncertainty into the damage predictions. We also investigate the influence of random-field correlation length on the identified Young's modulus fields. Furthermore, we compare two formulations of the damaged-state Young's modulus field: \textit{independent calibration} and \textit{reference-informed calibration}, where the latter uses a baseline Young's modulus field identified from undamaged-state measurements and modified by a bounded multiplicative damage field. The results show qualitative agreement between the two approaches in the identified damage patterns. We further demonstrate that reference-informed calibration requires an undamaged-state baseline for meaningful interpretation of the identified damage.

\medskip
\noindent\textbf{Keywords:} Damage identification; Model-form error; Embedding parameter uncertainty; Gaussian random field
\end{abstract}

\glsresetall

\section{Introduction}
\label{sec:intro}

\acrfull{shm} systems record the responses of civil engineering structures, such as accelerations and deflections. When combined with physics-based simulation models, these measurements can provide insights into latent structural properties, such as the state and extent of damage. This information can subsequently support decisions regarding the maintenance and repair of the structure. However, simulation model predictions often exhibit discrepancies with respect to the measured responses. Consequently, before a simulation model can be reliably used for predictive purposes, it must be calibrated using measurement data. This involves adjusting the model parameters to reduce the discrepancy between model predictions and observations.

The mismatch between model predictions and measurements can stem from several sources of uncertainty. Observation uncertainty reflects noise and errors in the measurement chain, whereas parameter uncertainty arises from imperfect knowledge of the system parameters. Other critical source responsible for the mismatch are the assumptions made during model development. These assumptions pertain to (a) the application of boundary conditions, e.g., perfectly rigid supports, or simplified application of loads that, in reality, vary spatially and temporally in a complex manner; (b) the specification of material properties, e.g., assuming a material parameter to be temporally invariant when, in reality, it is not; and (c) the selection of a constitutive law that does not capture the true material behaviour, e.g., linear elasticity for a nonlinear response. The resulting model is deficient and models the target physical system inaccurately, which leads to a systematic mismatch between model predictions and measurements. This mismatch is an error due to an inadequate model-form and is therefore, called \textit{model-form error} or \textit{model discrepancy} or \textit{model inadequacy}. The uncertainty in model predictions associated with the model-form error is known as \textit{model-form uncertainty}~\citep{Kennedy2001, Bi2023}. When encountered with a discrepancy between the model predictions and the measurements, a possible remedy is to improve the model. Model improvement constitutes a revision of the assumptions made in the existing model. However, the improvement is not always feasible or sufficient to eliminate the discrepancy entirely, due to limitations in the knowledge of the system or computational resources.

Bayesian inference provides a framework for model calibration by combining prior knowledge of uncertain model parameters with information from measurement data. Model-form error must be accounted for during Bayesian calibration.  If the entire mismatch is attributed to measurement noise, the posterior may concentrate around biased parameter values as more data are incorporated. In their seminal work, \citet{Kennedy2001} represented the discrepancy by a~\acrfull{gp} that is added to the model response and inferred jointly with the model parameters.  This additive formulation has two important limitations: (i) confounding between the discrepancy and model parameters, which complicates parameter identification~\citep{Brynjarsdottir2014}, and (ii) limited transferability of the discrepancy correction to unobserved~\acrshortpl{qoi}~\citep{Oliver2015,Sargsyan2019}. Embedded approaches address the latter limitation by representing model-form error through uncertain model parameters, whose inferred distributions are propagated through the simulation model to quantify uncertainty in its predictions~\citep{Sargsyan2015,Pernot2017a,Sargsyan2019}.

The parameterisation of a physical quantities in a~\acrshort{fe} model is another important aspect. In the context of damage identification, several approaches for modelling spatial distribution of stiffness exist. A straightforward method is to introduce an independent stiffness correction factor for each element. However, this results in a high-dimensional inference problem and may yield physically implausible stiffness distributions due to the independent adjustment of neighbouring elements.~\citet{Teughels2005} therefore approximated the stiffness distribution by damage functions, i.e., linear combinations of a few shape functions, and identified damage in reinforced concrete beams and a prestressed concrete bridge from measured eigenfrequencies and mode shapes by deterministic, sensitivity-based updating.~\citet{Adhikari2010} proposed distributed-parameter model updating, in which the unknown deviation of a spatially distributed property, such as the bending stiffness, from its nominal value is regarded as a realisation of a random field. The field is described using a truncated~\acrfull{kl} expansion whose coefficients are updated by optimisation. This replaces the element-wise or patch-wise parameterisation by a low-dimensional, spatially correlated representation of the unknown field. The~\acrshort{kl}-based representation has since been used within probabilistic frameworks.~\citet{Hoppe2023} identified the spatially varying stiffness of a cantilever beam by Bayesian inference on the~\acrshort{kl} coefficients from simulated static-deflection and eigenfrequency data.~\citet{Vereecken2020} described the parameters of a corrosion model by lognormal random fields and updated them from simulated strain and modal data by~\acrfull{mcmc} sampling. In these studies, model-form error is either not considered or is lumped together with the measurement noise into a Gaussian error term of prescribed variance~\citep{Vereecken2020}.

Works that account for model discrepancy explicitly in vibration-based identification mostly follow the additive formulation of~\citet{Kennedy2001}.~\citet{Jesus2019} described both the computer model and the discrepancy function by multiple-response~\acrshortpl{gp} in a modular Bayesian framework and detected damage from the change in discrete structural parameters between a reference and a current state, for a simulated cantilever beam and a suspension bridge monitored through displacements and natural frequencies.~\citet{Kosikova2023} identified discrete stiffness parameters from acceleration time histories, modelling the prediction error by a~\acrshort{gp} whose kernel is selected by Bayesian model selection. In both cases, the stiffness is described by a few discrete parameters, and the discrepancy is represented at the level of the measured response, so that the associated model-form uncertainty is not directly propagated to the identified stiffness distribution or to other~\acrshortpl{qoi}.

To the best of our knowledge, the embedded representation of model-form error has not yet been applied to the identification of a spatially heterogeneous stiffness, and thereby damage, field from experimental modal data. Such a representation allows the model-form uncertainty to be carried over to the identified stiffness and damage fields, which are the quantities on which the damage assessment is based.

In this work, we use experimental modal data from a progressively damaged reinforced concrete wall to perform damage identification. Following~\citep{Adhikari2010}, we represent the spatial heterogeneity of the Young's modulus using a random field parameterised by a truncated~\acrshort{kl} expansion. We also formulate the frequency measurement model in log-space to accommodate lognormally distributed natural frequencies while retaining an independent Gaussian likelihood model. To account for model-form error, we embed uncertainty in the model parameters and thereby obtain robust predictive distributions of the eigenfrequencies. We propagate this uncertainty to the identified Young's modulus field to quantify the influence of model-form uncertainty on its inferred spatial distribution. The influence of the assumed correlation length of the random field on the identified Young's modulus fields is also assessed.

We investigate two formulations of the damaged-state Young's modulus field:~\textit{independent calibration} and \textit{reference-informed calibration} using a bounded multiplicative damage field. The latter follows a formulation similar to that proposed by~\citet{Teughels2005}, which employs a two-step strategy in which a reference stiffness field calibrated using undamaged-state data is carried over multiplicatively to the damaged states. Both approaches yield qualitatively similar damage patterns. Additionally, we show that the reference-informed formulation requires recalibration using undamaged-state data to establish a baseline for interpreting the identified damage. Without this baseline, the identified damage states can be misinterpreted.

We organise the remainder of the paper as follows. In \Cref{sec:methodology}, we review Bayesian calibration, the treatment of model discrepancy and the~\acrshort{grf} representation of the material properties. In \Cref{sec:forward}, we present the~\acrshort{fe} eigenvalue problem and the two formulations of the Young's modulus field. In \cref{sec:probmodel}, we derive the likelihood functions for the measured eigenfrequencies and mode shapes. In \Cref{sec:results}, we describe the experiment, identify and analyse the model-form error to select the parameter in which we embed uncertainty, and discuss the identification results for the undamaged and damaged states. Finally, in \Cref{sec:conclusions}, we summarise the main findings and draw conclusions.
\section{Methodology}
\label{sec:methodology}
This section sets out the concepts on which the identification strategy of this paper rests. We first formulate parameter identification as an inverse problem, contrast deterministic optimisation with Bayesian inference, and motivate the Bayesian framework adopted in this work (\cref{sec:calibration}). We then explain why unaccounted model-form error makes the Bayesian posterior wrongly overconfident and review two approaches to represent to model the model-form error: the additive Kennedy--O'Hagan (KOH) discrepancy and the embedded model-form uncertainty in model parameters formulation adopted in the current work (\cref{sec:discrepancy_modelling}). Finally, we introduce the Gaussian random-field description of spatially varying material parameters and its~\acrfull{kl}-parameterisation (\cref{sec_grf}).

\subsection{Inverse Problem and Model Calibration}~\label{sec:calibration}
Let $\data$ collect $\nobs$ observations of the response of the real system at the spatial locations $\pos$, and let $\model(\pos; \thetavec)$ be a deterministic computational model parameterised by $\thetavec \in \Theta \subseteq \R^{n_\theta}$.

The two ways in which the data can be used to estimate the model parameters $\thetavec$ are deterministic optimisation and Bayesian inference. We discuss both the approaches briefly below.

\paragraph{Deterministic optimisation}~\\
The classical approach treats parameter identification as a deterministic inverse problem and seeks a single parameter vector $\thetavec^{\ast}$ that minimises the mismatch between the model response $\model(\pos; \thetavec)$ at the known inputs $\pos$ and the data vector $\data$,
\begin{equation}
  \thetavec^{\ast}
    = \operatorname*{arg\,min}_{\thetavec \in \Theta}
      \left\| \data - \model(\pos; \thetavec) \right\| ,
  \label{eq:deterministic-intro}
\end{equation}
for a chosen norm $\|\cdot\|$.

\paragraph{Bayesian inference}~\\
Bayesian inference updates a prior distribution $\prior$, encoding what is known about $\thetavec$
before the data are observed, into a posterior distribution $p(\thetavec \given \data)$ using Bayes'
rule,
\begin{equation}
  p(\thetavec \given \data)
    = \frac{\lik(\data \given \thetavec)\,\prior}{p(\data)} ,
  \label{eq:bayes-intro}
\end{equation}
where $\lik(\data \given \thetavec)$ is the likelihood implied by the
data-generating model, and $p(\data) = \int_{\Theta} \lik(\data \given \thetavec)\,\prior \,\mathrm{d}\thetavec$ is the evidence, a normalising constant that does not depend on $\thetavec$.

Inverse problems are generally ill-posed, characterised by the non-uniqueness of their solutions. The Bayesian framework naturally addresses this issue by providing a probability distribution over possible solutions rather than a single point estimate for $\thetavec$. It also captures correlations between parameters that the deterministic approach would miss. This is especially important in complex models where interactions between parameters can significantly influence the system's behaviour. Through the prior distribution, it incorporates existing knowledge and constraints on the parameters, guiding the inference process and mitigating the effects of ill-posedness. For these reasons, Bayesian inference is the framework adopted in this work. However, as discussed in the following, it is only reliable if the model-form error is properly accounted for. In the following, we introduce the concept of model discrepancy and what we mean by it.

\subsection{Model Discrepancy Modelling}
\label{sec:discrepancy_modelling}
The Bernstein--von Mises theorem states that under some regularity conditions, with increasing amounts of data, the posterior distribution of model parameters approaches a multivariate normal distribution centered at the maximum likelihood estimator in total variation distance,
\begin{equation}
  \left\|
    p(\thetavec \given \data)
    - \N\!\left( \hat{\thetavec},\; \nobs^{-1}\, \mathcal{I}(\thetavec_0)^{-1} \right)
  \right\|_{\mathrm{TV}}
  \xrightarrow[\; \nobs \to \infty \;]{} 0 ,
  \label{eq:bvm-intro}
\end{equation}
where $p(\thetavec \given \data)$ is the exact Bayesian posterior, $\hat{\thetavec}$ is the maximum-likelihood estimator (MLE), $\nobs$ is the number of observations, $\mathcal{I}(\thetavec_0)$ is the Fisher information evaluated at the data-generating parameter $\thetavec_0$, and $\|\cdot\|_{\mathrm{TV}}$ denotes the total variation distance between two distributions. The covariance $\nobs^{-1}\,\mathcal{I}(\thetavec_0)^{-1}$ shows that the covariance of the approximating Gaussian shrinks as $\nobs^{-1}$, so the posterior becomes increasingly concentrated around $\hat{\thetavec}$ as more data is collected.

\citet{Kleijn2012} extended the Bernstein--von Mises theorem to the case of parametric models with model-form errors. They showed that, under some regularity conditions, the posterior distribution still converges to a multivariate normal distribution centered at the MLE of the misspecified model. However, the credible sets (confidence intervals) derived from this posterior are generally incorrect and do not reflect the true uncertainty in the parameter estimates. Consequently, the model predictions may be overconfident and fail to capture the true variability in the system.~\citet{Sargsyan2019} demonstrated with an example, that when the model-form error is not taken into account, and the discrepancy between the model response and the measurement is attributed solely to the measurement noise, the posterior distribution narrows as more data is used for inference thereby becoming overconfident about the biased parameter estimates. Therefore, it is crucial to represent the uncertainty due to model-form error in the model predictions.

~\citet{Kennedy2001} proposed an additive discrepancy term to account for the model-form error. To avoid attributing the whole residual to noise, they modelled the discrepancy explicitly as a Gaussian process added to the model output,
\begin{equation}
  \data
    = \model(\pos; \thetavec)
      + \mfevec(\pos; \bm{\beta})
      + \noisevec ,
  \qquad
  \mfevec(\cdot) \sim \mathcal{GP}\!\big( m(\pos),\; C_{\delta}(\pos, \pos'; \bm{\beta}) \big),
  \label{eq:koh}
\end{equation}
and infer the joint posterior of the physical parameters $\thetavec$, the discrepancy hyperparameters $\bm{\beta}$ and the noise scale. The construction is non-intrusive: the existing model is used unchanged, which
is valuable when the model cannot readily be improved because of complexity, lack of knowledge, or limited computational resources.
One significant limitation of this approach is the non-transferability of the discrepancy correction to unobserved~\acrfullpl{qoi}~\citep{Oliver2015,Sargsyan2019}. Since the discrepancy in~\eqref{eq:koh} is defined at the level of the observed outputs, it corrects the model–data mismatch only for the measured quantities. Consequently, its corrective effect cannot be directly transferred to predictions of unobserved~\acrshort{qoi}. In this respect, the embedded approach offers a suitable alternative for representing model-form uncertainty, as it allows the effects of model-form discrepancies to be propagated to unobserved quantities. In what follows, we describe the embedded approach in detail.

\subsubsection{Embedded model-form uncertainty}~\label{sec:embedded}
In the embedded approach, the uncertainty in the model response due to the model-form error is represented through the model parameters~\citep{Sargsyan2015, Sargsyan2019}.
Mathematically, let $\thetaemb \subseteq \thetavec$ denote the subset of  parameters selected for the embedding and $\thetadet$ the remaining ones. The parameters $\thetaemb$ are defined as random variables that follow a probability distribution parameterised by $\hypvec$,
\begin{equation}
  \thetaemb \sim p(\thetaemb \given \hypvec),
  \label{eq:embedded-distribution}
\end{equation}
where $\hypvec$ collects, for example, the means and standard deviations of the embedded parameters. Unlike a prior, which encodes the knowledge available before the data are observed, $p(\thetaemb \given \hypvec)$ is part of the model itself and its parameters $\hypvec$ are unknown. For given values of $\hypvec$ and $\thetadet$, the model response $\model(\pos; \thetaemb, \thetadet)$ is therefore stochastic, and its variability represents the model-form uncertainty. The inference is carried out on the augmented parameter set $\thetaaug = \{ \hypvec, \thetadet \}$. This reformulation of the model parameters allows the posterior distributions of the embedded parameters and the model's predictive response to retain variability as more data are incorporated into the inference, since the embedded parameters remain probabilistic conditional on the inferred hyperparameters $\hypvec$. As the inferred uncertainty is attached to the physical parameters, so it can be propagated through the model to predict~\acrshortpl{qoi} that were not observed during calibration.

\citet{Sargsyan2015, Sargsyan2019} list several likelihood model choices for the embedded approach, including Approximate Bayesian Computation (ABC) likelihoods and~\citet{AndresArcones2026} proposed extensions to these likelihood models. In this work, we adopt the independent likelihood model~\citep{Sargsyan2019}.
For a given $\thetaaug$, let
\begin{equation}
\mathbf{y} = \model(\pos; \thetaemb, \thetadet) + \noisevec ,
\end{equation}
denote the stochastic prediction of the data $\data$. The likelihood then reads
\begin{equation}
  \lik(\data \given \thetaaug)
    = (2\pi)^{-\nobs/2} \prod_{i=1}^{\nobs} \sigma_{y,i}^{-1}
      \exp\!\left( -\frac{\big(d_i - \mu_{y,i}\big)^{2}}{2\sigma_{y,i}^{2}} \right) ,
  \label{eq:independent-likelihood}
\end{equation}
where $d_i$ is the $i$-th component of $\data$, $\mu_{y,i}$ is the mean and $\sigma_{y,i}$ is the standard deviation of the $i$-th component of $\mathbf{y}$.

In this work, the mean and variance of the forward model response are available in a closed form. When they are not available, as is often the case, they can be estimated using Monte Carlo sampling or other uncertainty propagation tools such as Polynomial Chaos Expansion (PCE) combined with adaptive sampling, which can help in reducing the forward model solves.

The selection of embedded parameters is crucial, as it determines which aspects of the model are treated as uncertain and, can capture the model-form error. Sensitivity analysis can help identify parameters with the greatest influence on the model response. In this study, the selection of the embedded parameter is guided by an analysis of the discrepancies between measured and model-predicted frequencies, complemented by an understanding of the underlying system physics.

\subsection{Gaussian Random Field}~\label{sec_grf}
A common source of model-form error is the inaccurate description of material parameters like Young's modulus and heat transfer coefficients in a model. In reality, these parameters may vary differently across the spatial domain, over time, or both, due to material imperfections, variations in material composition, or exposure to environmental conditions.~\acrfullpl{grf} provide an effective framework for modelling such spatial and temporal variations and their associated uncertainties while accounting for the correlation between parameter values at different points in the domain. In this work, we hypothesise that a~\acrshort{grf} description of the parameter can capture its underlying spatial variations in the physical system, thereby reducing the discrepancy between model predictions and measurements. By identifying a realisation of this random field that improves the agreement with the measurements, we aim to obtain a more faithful representation of the physical system and, consequently, gain insight into the spatial variability of the parameter.

A~\acrshort{grf} is a stochastic process such that any finite collection of its values $\{g(\pos_1), \dots, g(\pos_n)\}$ is jointly Gaussian. Therefore, it is fully characterised by its mean function $\rfmean$ and its covariance kernel $C(\pos, \pos') = \operatorname{Cov}[g(\pos), g(\pos')]$, which prescribes how strongly the field values at any two points $\pos$ and $\pos'$ covary. Using~\acrfull{kl} expansion, a~\acrshort{grf} $\rfg$ can be written as
\begin{equation}
  \rfg \;=\; \rfmean + \sum_{k=1}^{\infty}
             \sqrt{\klval}\, \klfun\, \xikl ,
  \qquad \xikl \overset{\text{iid}}{\sim} \N(0,1),
  \label{eq:kl-methodology}
\end{equation}
where $\rfmean$ is the mean of the field, the $\xikl$ are the standard-normal KL coordinates, and $(\klval, \klfun)$ are the eigenpairs of the covariance kernel obtained by solving the integral eigenvalue problem
\begin{equation}
  \int_\Omega C(\pos, \pos') \psi_k(\pos') \, \mathrm{d}\pos' = \klval \klfun .
  \label{eq:kl-evp}
\end{equation}
Since $C$ is symmetric and positive semi-definite, the eigenvalues are real and non-negative and are ordered as $\lambda_1 \geq \lambda_2 \geq \dots \geq 0$, and the eigenfunctions are chosen orthonormal in $L^2(\Omega)$, $\int_\Omega \psi_k(\pos)\,\psi_j(\pos)\,\mathrm{d}\pos = \delta_{kj}$. This orthonormality is what makes the KL coordinates $\xikl$ uncorrelated with unit variance, and hence, being Gaussian, independent.

In this work $C$ is taken to be a squared-exponential kernel given by,
\begin{equation}
  C(\pos, \pos')
    = \sigma_g^2 \exp\!\left( -\frac{\lVert \pos - \pos' \rVert^2}{2l^2} \right) ,
  \label{eq:sqexp-kernel}
\end{equation}
where $\sigma_g^2 = C(\pos, \pos)$ is the pointwise variance of the field and $l$ is the correlation length, which sets the distance over which the field values remain appreciably correlated. The kernel also characterises a stationary~\acrshort{grf} i.e., the variance $\sigma_g^2$ and correlation length $l$ are constant over the domain $\Omega$. In~\cref{sec:results}, the field varies only along the wall height $y$, and the corresponding correlation length is denoted by $l_y$.

A large correlation length results in a smooth and slowly varying field realisations. Additionally, a rapidly decaying eigenvalue spectrum of the KL expansion is obtained, which means only a few modes suffice to capture most of the field's variance. In contrast, a short correlation length permits more rapid spatial variations in the field and flattens the eigenvalue spectrum resulting in a slower decay of the KL eigenvalues. Therefore, a larger number of modes are required to achieve the same level of explained variance than in the case of a large correlation length.

For a given correlation length $l$, the number of retained KL modes, $\nxi$, is chosen to satisfy a prescribed variance-explanation threshold. We then parameterise the field in terms of the KL coefficients and infer their values from the available measurement data. This corresponds to estimating the set $\xivec = \{ \xi_1, \xi_2, \dots, \xi_{\nxi} \}$ from the measurements. The parameterised~\acrshort{grf} is given by
\begin{equation}
  \rfgp \;=\; \rfmean + \sum_{k=1}^{\nxi} \sqrt{\klval}\, \klfun\, \xikl .
  \label{eg:parameterised_grf}
\end{equation}

\section{Forward model and material parameterisation}
\label{sec:forward}

\subsection{Finite-element eigenvalue problem}

The forward model is the generalised eigenvalue problem
\begin{equation}
  \Kmat\!\left(\Efield\right) \modeshape
    = \angfreqj^{2}\, \Mmat\, \modeshape,
  \qquad \angfreqj = 2\pi \eigfreqj,
  \qquad j = 1, \dots, \nmodes ,
  \label{eq:evp}
\end{equation}
with $\Kmat$ and $\Mmat$ the assembled finite-element stiffness and mass
operators and $\modeshape \in \R^{\nfe}$ the vector of the $\nfe$ nodal displacement degrees of freedom of mode $j$.

\subsection{Young's modulus field}
We consider two formulations of the Young's modulus field, which is estimated using Bayesian inference based on the measurement data. 

\subsubsection{Independent calibration approach}\label{sec_ica}
In the first formulation, the fields corresponding to the undamaged and damaged states are identified independently using their respective measurement data. Consequently, the inference for the damaged state does not incorporate the Young's modulus field identified from the undamaged state data. This approach is hereafter referred to as the~\textit{independent calibration approach}. In this formulation, the Young's modulus field is expressed as the product of a scalar modulus $\Eprime$ and a unit-mean lognormal random field $\rff$. Therefore, 
\begin{equation}
  E(\pos) := \Eic(\pos;\thetavecic) = \Eprime\, \rff,
  \label{eq:E-split}
\end{equation}
where $\rfgp$ is the underlying~\acrshort{grf} from the~\cref{eg:parameterised_grf}. Additionally,
\begin{equation}
  \E[\rff] = 1 \implies \rfmean = -\tfrac{1}{2}\, \sigma^2_g.
\end{equation}
For the case, where $\Eprime$ is treated as a deterministic but unknown parameter, the inference parameter set is 
\begin{equation}
  \thetavecic = \{ \Eprime, \xivec \}, \quad \text{where } \xivec = \{ \xikl \}_{k=1}^{\nxi} .
  \label{eq_inference_parameters_ica_no_embedding}
\end{equation}
Under the embedded-parameter setting, $\Eprime$ is defined as a lognormal random variable given by,
\begin{equation}
  \Eprime \sim \Lognormal\!\left(\mulnEp,\ \siglnEp^{2}\right),
  \label{eq:Eprime-lognormal}
\end{equation}
where $\mulnEp$ and $\siglnEp^{2}$ are the mean and the variance of the underlying normal distribution, i.e., $ \ln \Eprime \sim \mathcal{N}(\mulnEp, \siglnEp^2)$. The mean $\mu_{\Eprime}$ and the variance $\sigma_{\Eprime}^{2}$ of $\Eprime$ are given by,
\begin{equation}
 \mu_{\Eprime} = \exp\!\left(\mulnEp + \frac{1}{2}\, \siglnEp^2\right), \quad
 \sigma_{\Eprime}^2 = \left(\exp(\siglnEp^2) - 1\right) \exp\!\left(2\mulnEp + \siglnEp^2\right) .
\end{equation}
Consequently, the inference parameter set $\thetavecice$ for the embedded-parameter setting is written as
\begin{equation}
  \thetavecice = \{ \mu_{\Eprime}, \siglnEp, \xivec \}, \quad \text{where } \xivec = \{ \xikl \}_{k=1}^{\nxi}.
  \label{eq_inference_parameters_ica_embedding}
\end{equation}

\subsubsection{Reference-informed calibration approach}\label{sec_rica}
In the second formulation, the Young's modulus field of the damaged state is expressed as the product of the reference field identified from the undamaged-state data using the independent calibration approach and a damage field that accounts for the stiffness reduction due to damage. Therefore, this formulation incorporates information from the undamaged state into the inference for the damaged state. We refer to this approach as the~\textit{reference-informed calibration approach}. Accordingly, the Young's modulus field is formulated as follows:
\begin{equation}
  E(\pos) := \Eric(\pos;\thetavecric) = E_\text{ref}(\pos)\,\bigl(1 - d(\pos;\thetavecric)\bigr),
  \label{eq:damage-field}
\end{equation}

where $E_\text{ref}(\pos)$ is the Young's modulus field from~\cref{eq:E-split} evaluated at the~\acrshort{map} estimate of the model parameters $\thetavecice$ calibrated on the undamaged-state dataset $\fdataref$ (see~\cref{sec:results-undamaged-embedded}). Equivalently, we write,
\begin{equation}
  E_\text{ref}(\pos) = \Eic(\pos;\thetavecice^\text{MAP}(\fdataref)).
\end{equation}
The spatial variation of this field is fixed at the~\acrshort{map} estimate. However, it remains stochastic  through $\Eprime$, which is a lognormal distribution as specified in the~\cref{eq:Eprime-lognormal}. 

The damage field $d(\pos;\thetavecric)$ is obtained via inverse transform sampling from a separate zero-mean, unit-variance truncated~\acrshort{grf}
\begin{equation}
  \rfhp := \sum_{k=1}^{\nzeta} \sqrt{\klvalh}\,\klfunh\,\zetakl ,
  \label{eq:damage-grf}
\end{equation}
whose~\acrshort{kl} eigenpairs are $(\klvalh, \klfunh)$. $\zetakl$ are the standard-normal coordinates which form the inference parameter set for reference-informed calibration formulation. Therefore,
\begin{equation}
  \thetavecric := \zetavec = \{ \zetakl \}_{k=1}^{\nzeta} .
\end{equation}
In the following, we drop the field parameterisations for notational simplicity.
Further, the damage field is bounded, $d(\pos)\in[0,d_{\max})$ with $d_{\max}\le 1$, which ensures that $E(\mathbf{x})$ is strictly positive and does not exceed $E_\text{ref}(\pos)$. $d_{\max}$ sets the upper bound of the damage field.

The field $d(\pos)$ has at every point $\pos$, a truncated-exponential marginal density given by,
\begin{equation}
p_{d(\pos)}(d) := \frac{\alpha e^{-\alpha d}}{1-e^{-\alpha d_{\max}}} \quad \forall\, d \in [0,d_{\max}),
\label{eq_truncated_exponential_pdf}
\end{equation}
which has its mode at $d=0$ and decreases monotonically in $d$. From inverse transform sampling, we obtain the damage field as follows:
\begin{equation}
    d(\pos) = -\frac{1}{\alpha}\ln\!\Bigl(1 - U(\pos)\bigl(1-e^{-\alpha d_{\max}}\bigr)\Bigr), 
    \label{eq:damage-pit}
\end{equation}
where $U(\pos)= \Phi\bigl(Z(\pos)\bigr)$ is the uniform random field obtained from the~\acrshort{cdf} $\Phi$ of the standard normal field $Z(\pos)$. Samples of $U(\pos)$ resulting from different realisations of $Z(\pos)$ are transformed via the inverse~\acrshort{cdf} of the truncated exponential distribution in the~\cref{eq:damage-pit} to obtain the damage field $d(\pos)$ samples. The parameter $\alpha > 0$ controls the decay rate of the truncated exponential distribution. $d_{\max}$ and $\alpha$ are held fixed and known a priori during the inference process.

\section{Probabilistic model}\label{sec:probmodel}
\paragraph{Observation operator}~\\
The model mode shape $\modeshape \in \R^{\nfe}$ in~\cref{eq:evp} collects the nodal degrees of freedom of the~\acrshort{fe} displacement field, whereas a measured mode shape $\dataphi \in \R^{\ndof}$ collects the displacement components measured by $\ndof$ sensors, where sensor $s$ is located at $\pos_s$ and measures along the unit direction $\mathbf{n}_s$. The sensor locations in general do not coincide with mesh nodes. The two are related by the linear observation operator $\Hobs \in \R^{\ndof \times \nfe}$, which evaluates the~\acrshort{fe} interpolant of the mode shape at the sensor locations and projects it onto the measurement directions,
\begin{equation}
  \big(\Hobs \modeshape\big)_s
    = \mathbf{n}_s \cdot \mathbf{u}_h(\pos_s;\modeshape)
    = \sum_{i=1}^{\nfe} H_{si}\, \phi_{j,i},
  \qquad
  H_{si} = \mathbf{n}_s \cdot \mathbf{N}_i(\pos_s),
  \qquad s = 1, \dots, \ndof ,
  \label{eq:obs-operator}
\end{equation}
where $\mathbf{u}_h(\pos;\modeshape) = \sum_{i=1}^{\nfe} \phi_{j,i}\, \mathbf{N}_i(\pos)$ is the displacement field of mode $j$ and $\mathbf{N}_i$ are the vector-valued~\acrshort{fe} basis functions. $\Hobs$ depends only on the mesh and the sensor layout, not on the inference parameters, and is therefore assembled once. All comparisons between model and measured mode shapes are made on the sensor-level vectors $\Hobs\modeshape$.

\paragraph{Mode matching}~\\
The modes from the~\acrshort{fe} model are matched to the measured mode shapes using the highest~\acrfull{mac} value between $\Hobs\bm{\phi}_i$ and $\dataphi$. The~\acrshort{mac} value is the squared normalised inner product of mode shape vectors which ranges from $0$ to $1$. A~\acrshort{mac} value of $1$ indicates that the two mode shapes represent the same physical deformation mode and a value of $0$ indicates that the two mode shapes are orthogonal and represent completely different deformation modes.
\paragraph{Likelihood of the measured frequencies}~\\
We assume that the measured frequencies follow a lognormal distribution to account for multiplicative measurement noise. Based on this assumption, we derive the independent normal likelihood function for the measured frequencies, which requires the logarithmic transformation of both the measured and predicted frequencies.

The measured frequency $\datafreq$ of mode $j$ is assumed to differ from the model-predicted frequency $\eigfreqj$ by a multiplicative measurement noise term $\varepsilon_j$, such that
\begin{equation}
\datafreq = \eigfreqj\,\varepsilon_j ,
\label{eqn:freq-measurement-noise}
\end{equation}
where $\varepsilon_j$ obeys a lognormal distribution, with unit mean, $\E[\varepsilon_j] = 1$, and $\ln\varepsilon_j \sim \N(\mulneps, \siglneps^{2})$. Consequently,
\begin{equation}
  \mulneps = -\frac{\siglneps^{2}}{2} ,
  \label{eq:wu-noise-mean}
\end{equation}
and
\begin{equation}
  \operatorname{Var}[\varepsilon_j]
    = e^{\siglneps^{2}} - 1 .
  \label{eq:wu-noise-var}
\end{equation}
Recall that in the embedded-parameter formulation, $\Eprime$ is modelled as a lognormal random variable (see \cref{eq:Eprime-lognormal}). During inference, the uncertainty in $\Eprime$ is propagated through the \acrshort{fe} model, while the underlying random field $\rff$ is held fixed for each sample of the inference parameter set. Consequently, $\Eprime$ uniformly scales the Young's modulus field without altering its spatial variation. Since the natural frequencies of a structure scale with the square root of a uniform stiffness scaling factor, therefore, $\eigfreqj = \eigfreqj^{(1)}\sqrt{\Eprime}$ where $\eigfreqj^{(1)}$ denotes the $j$-th natural frequency obtained by solving the eigenvalue problem~\eqref{eq:evp} for $\Eprime = \SI{1}{\giga\pascal}$. This concludes that $\eigfreqj$ is also lognormally distributed and is given by,
\begin{equation}
  \eigfreqj
    \sim \Lognormal\!\left(
      \ln\eigfreqj^{(1)} + \frac{\mulnEp}{2},\;
      \frac{\siglnEp^{2}}{4} \right).
  \label{eq:wu-freq-lognormal}
\end{equation}
Since $\ln\eigfreqj$ and $\ln\varepsilon_j$ are independent normally distributed random variables, their sum, $\ln\datafreq$, is also normally distributed. Thus,
\begin{equation}
\ln\datafreq \sim \N(\mufj, \sigf^{2}),
\label{eq:wu-lnfhat}
\end{equation}
where the mean $\mufj$ and variance $\sigf^{2}$ are given by
\begin{equation}
\mufj = \ln\eigfreqj^{(1)} + \frac{\mulnEp}{2} - \frac{\siglneps^{2}}{2},
\qquad
\sigf^{2} = \frac{\siglnEp^{2}}{4} + \siglneps^{2} .
\label{eq:wu-moments}
\end{equation}
The independent likelihood approximation of the $\nmodes$ measured frequencies, evaluated in log-space, is
therefore
\begin{equation}
  \lik(\ln\hat{\bm{\eigfreq}} \given \thetavec)
    = (2\pi)^{-\nmodes/2} \prod_{j=1}^{\nmodes} \sigf^{-1}
      \exp\!\left( -\frac{\big(\ln\datafreq - \mufj\big)^{2}}{2\sigf^{2}} \right).
  \label{eq:wu-loglik}
\end{equation}

\paragraph{Likelihood of the measured mode shapes}~\\
An eigenvector is defined only up to a scalar factor, so the observed model mode shape $\Hobs\bm{\phi}_{j}$ is first aligned to the measured one $\dataphi$ by the least-squares factor
\begin{equation}
  \gammaj = \frac{\Hobs\bm{\phi}_{j} \cdot \dataphi}{\lVert \Hobs\bm{\phi}_{j} \rVert^{2}} ,
  \qquad
  \resj = \dataphi - \gammaj\, \Hobs\bm{\phi}_{j} ,
  \label{eq:phi-gamma}
\end{equation}
which minimises $\lVert \dataphi - \gamma\,\Hobs\bm{\phi}_{j} \rVert$ over $\gamma$. $\resj$ is the remaining residual. It is assumed to be Gaussian, independent across the sensor DOFs and across modes, with a standard deviation proportional to the norm of the measured mode shape~\citep{Simoen2015},
\begin{equation}
  \resj \sim \N\!\big(\mathbf{0},\ \sigphij^{2}\,\mathbf{I}_{\ndof}\big),
  \qquad
  \sigphij = \sigphinoise\,\lVert \dataphi \rVert .
  \label{eq:phi-noise}
\end{equation}
The likelihood of the $\nmodes$ measured mode shapes is then
\begin{equation}
  \lik(\hat{\bm{\phi}} \given \thetavec)
    = \prod_{j=1}^{\nmodes}
      \big(2\pi\sigphij^{2}\big)^{-\ndof/2}
      \exp\!\left( -\frac{\lVert \resj \rVert^{2}}{2\,\sigphij^{2}} \right).
  \label{eq:phi-loglik}
\end{equation}

\paragraph{Posterior}~\\
Assuming the frequency and mode-shape measurement errors to be independent, the joint likelihood factorises and the posterior becomes
\begin{equation}
  \post \;\propto\;
    \lik(\ln\hat{\bm{\eigfreq}} \given \thetavec)\,
    \lik(\hat{\bm{\phi}} \given \thetavec)\,
    \prior ,
  \label{eq:posterior-joint}
\end{equation}
which, on substituting \cref{eq:wu-loglik,eq:phi-loglik} and dropping constants, reads
\begin{equation}
  \post \;\propto\;
    \prior\,
    \prod_{j=1}^{\nmodes}
      \sigf^{-1}
      \exp\!\left( -\frac{\big(\ln\datafreq - \mufj\big)^{2}}{2\sigf^{2}} \right)
      \exp\!\left( -\frac{\lVert \resj \rVert^{2}}{2\,\sigphij^{2}} \right).
  \label{eq:posterior-expanded}
\end{equation}

\section{Results}\label{sec:results}

\subsection{Experimental setup and data}
\label{subsec_experimental_setup_and_data}
    \cref{fig_sensor_placement} showcases the experimental setup. A reinforced concrete wall specimen, constructed using $\text{C}30/37$-grade concrete and $\text{B}500\text{SA}$-grade reinforcement, is instrumented with $24$ accelerometers arranged in a $4 \times 6$ grid on its surface. These sensors measure $1$D-accelerations in the out-of-plane direction ($x$-direction) at the sampling rate of $\SI{2048}{\hertz}$. The measurements are collected by exciting the wall with a hammer blow $F_\mathrm{exc}$ at the location shown with a green circle. The wall is constrained at the bottom and therefore undergoes a cantilever-type deformation when impacted. The acceleration measurements are recorded for the reference undamaged state of the wall. Thereafter, the wall is subjected to progressive loading to induce damage. For this purpose, a three-point bending setup is used. The boundary conditions for this setup are shown in blue in \cref{fig_sensor_placement}. The damage is produced by applying load $F_\mathrm{hyd}$ in the $x$-direction at the location shown with a blue square
    by a hydraulic actuator. After each loading stage, the acceleration measurements are recorded to capture the damaged state response of the wall. The Dirichlet boundary conditions from the three-point bending setup are removed for the acceleration measurements, which are performed under the cantilever-type Dirichlet boundary conditions. Additionally, the locations of cracks that appear during each loading stage are documented (see \cref{fig_e8_cracks}). 
    \begin{figure}[h]
        \centering
\begin{tikzpicture}[scale=0.75, font=\footnotesize]
    \pgfmathsetmacro{\rectWidth}{4.5}
    \pgfmathsetmacro{\rectHeight}{\rectWidth*2}

    \draw[thick] (0, 0) rectangle (\rectWidth, \rectHeight);
    \draw[thick] (0, 0.1*\rectHeight) -- (\rectWidth, 0.1*\rectHeight);

    \draw[thick, blue] (0.4*\rectWidth, 0.5*\rectHeight) rectangle (0.6*\rectWidth, 0.6*\rectHeight);

    \draw[thick, olive!40!green] (0.925*\rectWidth, 0.83*\rectHeight) circle (5pt) node at (0.925*\rectWidth, 0.83*\rectHeight) {+};
    
    \draw[thin] (1.025*\rectWidth, 0.83*\rectHeight) -- (1.175*\rectWidth, 0.83*\rectHeight);
    \draw[thin] (1.025*\rectWidth, \rectHeight) -- (1.175*\rectWidth, \rectHeight);
    \draw[thin] (1.15*\rectWidth, 0.83*\rectHeight) -- (1.15*\rectWidth, \rectHeight) node[midway, rotate=90, anchor=south] {0.34} ;

    \draw[thin] (\rectWidth, 1.03*\rectHeight) -- (\rectWidth, 1.07*\rectHeight);
    \draw[thin] (0.925*\rectWidth, 0.86*\rectHeight) -- (0.925*\rectWidth, 1.07*\rectHeight); 
    \draw[thin, <-] (\rectWidth, 1.05*\rectHeight) -- (1.25*\rectWidth, 1.05*\rectHeight) node[midway, anchor=south] {0.075};
    \draw[thin, ->] (0.85*\rectWidth, 1.05*\rectHeight) -- (0.925*\rectWidth, 1.05*\rectHeight) ;
    
    \foreach \i in {0,1,2,3,4} {
    \pgfmathsetmacro{\yPos}{(0.25+0.15*\i)*\rectHeight}
    \fill[red] (0.025*\rectWidth, \yPos) circle (2pt);
    \pgfmathsetmacro{\labelPos}{21-4*\i}
    \pgfmathsetmacro{\integerResult}{int(\labelPos)}
    \node[anchor=north ] at (0.04*\rectWidth, \yPos) {\integerResult};
    }
    \foreach \i in {0,1,2,3,4} {
    \pgfmathsetmacro{\yPos}{(0.25+0.15*\i)*\rectHeight}
    \fill[red] (0.25*\rectWidth, \yPos) circle (2pt);
    \pgfmathsetmacro{\labelPos}{22-4*\i}
    \pgfmathsetmacro{\integerResult}{int(\labelPos)}
    \node[anchor=north ] at (0.25*\rectWidth, \yPos) {\integerResult};
    }
    \foreach \i in {0,1,2,3,4} {
    \pgfmathsetmacro{\yPos}{(0.25+0.15*\i)*\rectHeight}
    \fill[red] (0.75*\rectWidth, \yPos) circle (2pt);
    \pgfmathsetmacro{\labelPos}{23-4*\i}
    \pgfmathsetmacro{\integerResult}{int(\labelPos)}
    \node[anchor=north ] at (0.75*\rectWidth, \yPos) {\integerResult};
    }
    \foreach \i in {0,1,2,3,4} {
    \pgfmathsetmacro{\yPos}{(0.25+0.15*\i)*\rectHeight}
    \fill[red] (0.975*\rectWidth, \yPos) circle (2pt);
    \pgfmathsetmacro{\labelPos}{24-4*\i}
    \pgfmathsetmacro{\integerResult}{int(\labelPos)}
    \node[anchor=north ] at (0.955*\rectWidth, \yPos) {\integerResult};
    }
    \fill[red] (0.025*\rectWidth, 0.9875*\rectHeight) circle (2pt);
    \node[anchor=north ] at (0.04*\rectWidth, 0.9875*\rectHeight) {1};
    \fill[red] (0.25*\rectWidth, 0.9875*\rectHeight) circle (2pt);
    \node[anchor=north ] at (0.25*\rectWidth, 0.9875*\rectHeight) {2};
    \fill[red] (0.75*\rectWidth, 0.9875*\rectHeight) circle (2pt);
    \node[anchor=north ] at (0.75*\rectWidth, 0.9875*\rectHeight) {3};
    \fill[red] (0.975*\rectWidth, 0.9875*\rectHeight) circle (2pt);
    \node[anchor=north ] at (0.955*\rectWidth, 0.9875*\rectHeight) {4};

    \draw[thin] (-0.1*\rectWidth, 0.) -- (-0.1*\rectWidth, 0.1*\rectHeight) node[midway, rotate=90, anchor=south] {0.2};
    \draw[thin] (-0.1*\rectWidth, 0.1*\rectHeight) -- (-0.1*\rectWidth, 0.25*\rectHeight) node[midway, rotate=90, anchor=south] {0.3};
    \draw[thin] (-0.1*\rectWidth, 0.25*\rectHeight) -- (-0.1*\rectWidth, 0.4*\rectHeight) node[midway, rotate=90, anchor=south] {0.3};
    \draw[thin] (-0.1*\rectWidth, 0.4*\rectHeight) -- (-0.1*\rectWidth, 0.55*\rectHeight) node[midway, rotate=90, anchor=south] {0.3};
    \draw[thin] (-0.1*\rectWidth, 0.55*\rectHeight) -- (-0.1*\rectWidth, 0.7*\rectHeight) node[midway, rotate=90, anchor=south] {0.3};
    \draw[thin] (-0.1*\rectWidth, 0.7*\rectHeight) -- (-0.1*\rectWidth, 0.85*\rectHeight) node[midway, rotate=90, anchor=south] {0.3};
    \draw[thin] (-0.1*\rectWidth, 0.85*\rectHeight) -- (-0.1*\rectWidth, 0.9875*\rectHeight) node[midway, rotate=90, anchor=south] {0.3};

    \draw[thin] (-0.125*\rectWidth,  0.) -- (-0.075*\rectWidth, 0.); 
    \draw[thin] (-0.125*\rectWidth,  0.1*\rectHeight) -- (-0.075*\rectWidth, 0.1*\rectHeight); 
    \draw[thin] (-0.125*\rectWidth, 0.9875*\rectHeight) -- (-0.075*\rectWidth, 0.9875*\rectHeight);  
    \foreach \i in {0,1,2,3,4} {
    \pgfmathsetmacro{\yPos}{(0.25+0.15*\i)*\rectHeight}
    \pgfmathsetmacro{\yPosLabel}{(0.29+0.15*\i)*\rectHeight}
    \draw[thin] (-0.125*\rectWidth, \yPos) -- (-0.075*\rectWidth, \yPos);
    }   
    \draw[thin] (0.025*\rectWidth,  -0.07*\rectHeight) -- (0.25*\rectWidth, -0.07*\rectHeight) node[midway, anchor=south] {0.25};
    \draw[thin] (0.25*\rectWidth,  -0.07*\rectHeight) -- (0.75*\rectWidth, -0.07*\rectHeight) node[midway, anchor=south] {0.5};
    \draw[thin] (0.75*\rectWidth,  -0.07*\rectHeight) -- (0.975*\rectWidth, -0.07*\rectHeight) node[midway, anchor=south] {0.25};
    
    \draw[thin] (0.025*\rectWidth,  -0.0575*\rectHeight) -- (0.025*\rectWidth, -0.0825*\rectHeight);
    \draw[thin] (0.25*\rectWidth,  -0.0575*\rectHeight) -- (0.25*\rectWidth, -0.0825*\rectHeight);
    \draw[thin] (0.75*\rectWidth,  -0.0575*\rectHeight) -- (0.75*\rectWidth, -0.0825*\rectHeight);
    \draw[thin] (0.975*\rectWidth,  -0.0575*\rectHeight) -- (0.975*\rectWidth, -0.0825*\rectHeight);

    \pgfmathsetmacro{\spacer}{8}
    \pgfmathsetmacro{\thickness}{4.5}
    \pgfmathsetmacro{\height}{2*\thickness}
    \pgfmathsetmacro{\length}{0.85*\thickness}
    \coordinate (A) at (\spacer+0,0);
    \coordinate (B) at (\spacer+0,0.1*\height);
    \coordinate (C) at (\spacer+0.412*\length, 0.1*\height);
    \coordinate (D) at (\spacer+0.412*\length, \height);
    \coordinate (E) at (\spacer+0.588*\length, \height);
    \coordinate (F) at (\spacer+0.588*\length, 0.1*\height);
    \coordinate (G) at (\spacer+\length,0.1*\height);
    \coordinate (H) at (\spacer+\length,0);    
    
    \draw[,orange,thick,->] (0,0) -- (0.075*\rectHeight,0) node[anchor=south] {z};
    \draw[orange,thick,->] (0,0) -- (0,0.075*\rectHeight) node[anchor= east] {y};
        
    \draw[thick] (A) -- (B) -- (C) -- (D) -- (E) -- (F) -- (G) -- (H) -- cycle;

    \draw[thin] (\spacer-0.1*\thickness,  0) -- (\spacer-0.1*\thickness, \height) node[midway, rotate=90, anchor=south] {2};
    \draw[thin] (\spacer-0.125*\thickness,  0) -- (\spacer-0.075*\thickness, 0);
    \draw[thin] (\spacer-0.125*\thickness,  \height) -- (\spacer-0.075*\thickness, \height);

    \draw[thin] (\spacer,  -0.09*\height) -- (\spacer+\length, -0.09*\height) node[midway, anchor=south] {0.85};
    \pgfmathparse{0.09+0.0125} \let\upone\pgfmathresult
    \pgfmathparse{0.09-0.0125} \let\downone\pgfmathresult
    \draw[thin] (\spacer, -\upone*\height) -- (\spacer, -\downone*\height);
    \draw[thin] (\spacer+\length, -\upone*\height) -- (\spacer+\length, -\downone*\height);

    \draw[thin] (\spacer+0.412*\length, 1.05*\height) -- (\spacer+0.588*\length, 1.05*\height) node[midway, anchor=south] {0.15};
    \pgfmathparse{1.05+0.0125} \let\uptwo\pgfmathresult
    \pgfmathparse{1.05-0.0125} \let\downtwo\pgfmathresult
    \draw[thin] (\spacer+0.412*\length, \uptwo*\height) -- (\spacer+0.412*\length, \downtwo*\height);
    \draw[thin] (\spacer+0.588*\length, \uptwo*\height) -- (\spacer+0.588*\length, \downtwo*\height);

    \foreach \i in {0,1,2,...,19} {
    \pgfmathsetmacro{\upcoord}{(0.05*(\i+1))*\length}
     \draw[olive!40!green, thick] (\spacer+\upcoord, 0) -- (\spacer+\upcoord-0.02*\height, -0.02*\height);
    }

    \begin{scope}[shift={(2*\spacer+\length,0)}, xscale=-1]
    \pgfmathsetmacro{\xlength}{0.1*\length}
    \pgfmathsetmacro{\ylength}{0.578*\xlength}
    \coordinate (I) at (\spacer+0.588*\length, 0.15*\height);
    \coordinate (J) at (\spacer+0.588*\length+\xlength, +0.15*\height+\ylength);
    \coordinate (K) at (\spacer+0.588*\length+\xlength, 0.15*\height-\ylength);
    \draw[blue, thick] (I) -- (J) -- (K) -- cycle;

    \pgfmathsetmacro{\radiusone}{0.025*\length}
    \draw [blue, thick] (\spacer+0.588*\length+\xlength+\radiusone,0.15*\height-0.525*\ylength) circle (\radiusone);
    \draw [blue, thick](\spacer+0.588*\length+\xlength+\radiusone,0.15*\height+0.525*\ylength) circle (\radiusone);
    
    \coordinate (L) at (\spacer+0.588*\length+\xlength+2*\radiusone, 0.15*\height+1.25*\ylength);
    \coordinate (M) at (\spacer+0.588*\length+\xlength+2*\radiusone, 0.15*\height-1.25*\ylength);
    \draw[blue, thick] (L) -- (M);

    \foreach \i in {0,1,2,3} {
    \pgfmathsetmacro{\upcoord}{(0.045*\i)*\length}
     \draw[blue, thick] (\spacer+0.588*\length+\xlength+2*\radiusone, 0.15*\height-1.25*\ylength+\upcoord) -- (\spacer+0.588*\length+\xlength+2*\radiusone + 0.015*\height, 0.15*\height-1.25*\ylength + \upcoord + 0.015*\height);
    }

    \coordinate (N) at (\spacer+0.588*\length, 0.95*\height);
    \coordinate (O) at (\spacer+0.588*\length+\xlength, +0.95*\height+\ylength);
    \coordinate (P) at (\spacer+0.588*\length+\xlength, 0.95*\height-\ylength);
    \draw[blue, thick] (N) -- (O) -- (P) -- cycle;

    \draw [blue, thick] (\spacer+0.588*\length+\xlength+\radiusone,0.95*\height-0.525*\ylength) circle (\radiusone);
    \draw [blue, thick](\spacer+0.588*\length+\xlength+\radiusone,0.95*\height+0.525*\ylength) circle (\radiusone);
    
    \coordinate (Q) at (\spacer+0.588*\length+\xlength+2*\radiusone, 0.95*\height+1.25*\ylength);
    \coordinate (R) at (\spacer+0.588*\length+\xlength+2*\radiusone, 0.95*\height-1.25*\ylength);
    \draw[blue, thick] (Q) -- (R);

    \foreach \i in {0,1,2,3} {
    \pgfmathsetmacro{\upcoord}{(0.045*\i)*\length}
     \draw[blue, thick] (\spacer+0.588*\length+\xlength+2*\radiusone, 0.95*\height-1.25*\ylength+\upcoord) -- (\spacer+0.588*\length+\xlength+2*\radiusone + 0.015*\height, 0.95*\height-1.25*\ylength + \upcoord + 0.015*\height);
    }
    \end{scope}
    \draw[blue, line width=2pt] (\spacer+0.588*\length, 0.5*\height) -- (\spacer+0.588*\length, 0.6*\height);
    \draw[blue, thick, -stealth] (\spacer+0.588*\length+0.3*\length, 0.55*\height) -- (\spacer+0.588*\length+0.02*\length, 0.55*\height) node[pos=0.4, anchor=south] {$F_\mathrm{hyd}$};

    \foreach \i in {0,1,2,3,4} {
    \fill[red] (\spacer+0.588*\length, {(0.25+0.15*\i)*\height}) circle (2pt);
    }
    \fill[red] (\spacer+0.588*\length, 0.9875*\height) circle (2pt);

    \draw[olive!40!green, line width=2pt] ([yshift=-5pt]\spacer+0.412*\length, 0.83*\height) -- ([yshift=5pt]\spacer+0.412*\length, 0.83*\height);
    \draw[olive!40!green, thick, -stealth] (\spacer+0.412*\length-0.3*\length, 0.83*\height) -- (\spacer+0.412*\length-0.02*\length, 0.83*\height) node[pos=0.4, anchor=south] {$F_\mathrm{exc}$};

    \draw[orange,thick,->] (\spacer,0) -- (\spacer+0.075*\rectHeight,0) node[anchor=south] {x};
    \draw[orange,thick,->] (\spacer,0) -- (\spacer,0.075*\rectHeight) node[anchor= east] {y};

\end{tikzpicture}

        \caption{Spatial distribution of accelerometers over the domain (red), Dirichlet and Neumann boundary conditions associated with the damage-inducing load $F_{\mathrm{hyd}}$ (blue) and the hammer strike $F_{\mathrm{exc}}$ used for acceleration measurements (green). All dimensions are given in meters.}~\label{fig_sensor_placement}    
    \end{figure}
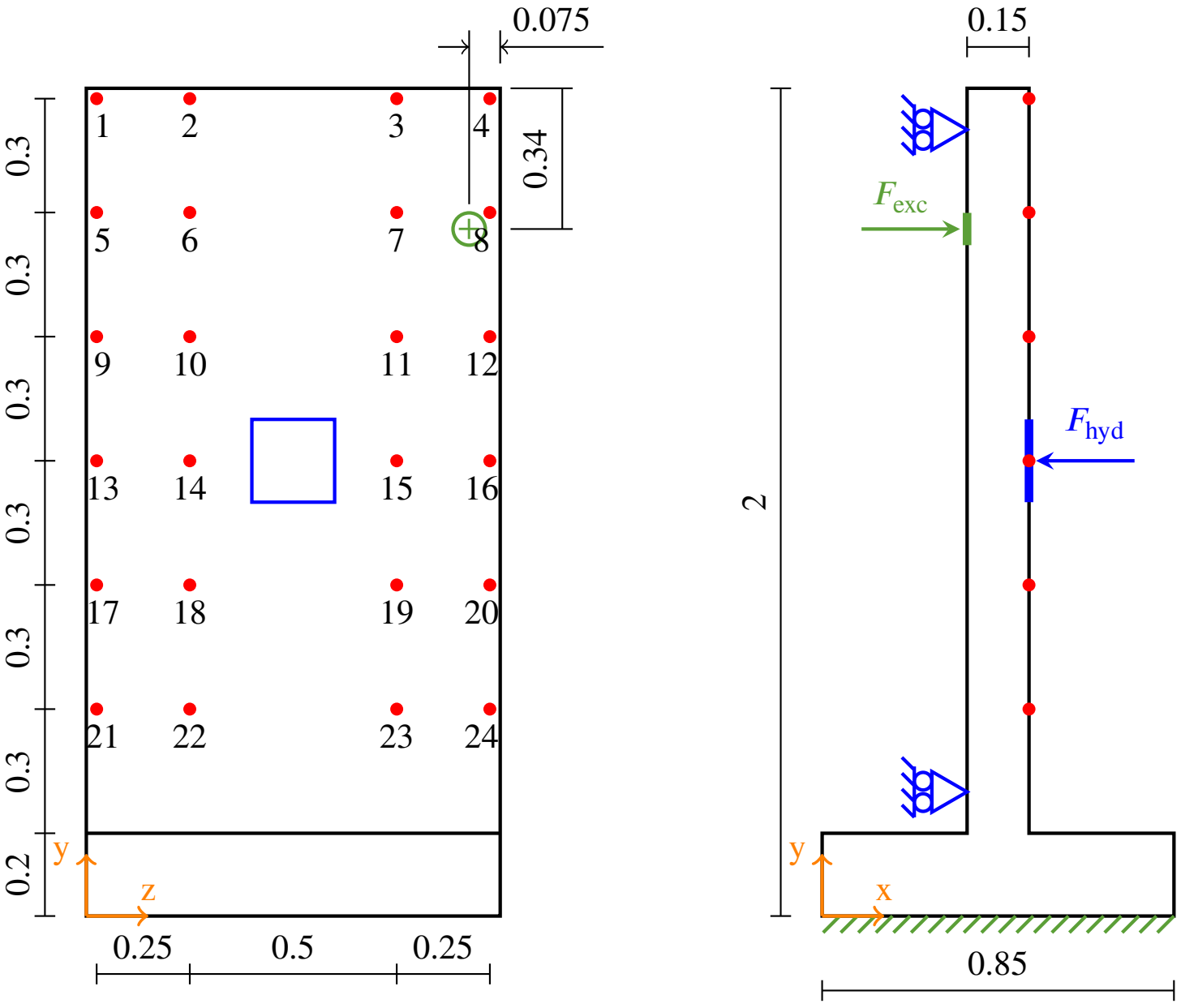
    \begin{figure}[h]
        \centering
        \includegraphics[width=0.35\textwidth]{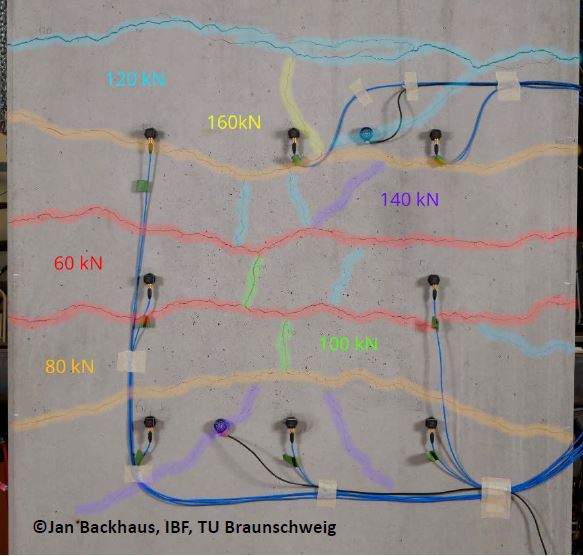}
        \caption{Observed crack pattern on the wall surface, colour-coded by the loading stage at which each crack appeared. Photo: Jan Backhaus, IBF, TU Braunschweig ; adapted from~\citep{Winkler2024}.}~\label{fig_e8_cracks}
    \end{figure}
    For the subsequent analysis, the acceleration measurements corresponding to the undamaged reference state and the two damaged states under $\SI{60}{\kilo\newton}$ and $\SI{80}{\kilo\newton}$ loading are considered. The selection of these cases is motivated by the comparatively simple damage patterns observed at these load levels, consisting exclusively of transverse cracks, with no longitudinal cracks present. This facilitates the modelling and representation of the damage in the analysis. Furthermore, it allows the proposed approach to be evaluated under relatively simple and controlled damage scenarios before considering more complex damage patterns. The acceleration measurements were converted into the modal frequencies and mode shapes for analysis using the~\acrfull{ssi} method. The stable modes identified from the~\acrshort{ssi} results for the undamaged-state measurements were first matched to the~\acrshort{fe} model modes using the~\acrshort{mac}. The~\acrshort{ssi} modes exhibiting the highest~\acrshort{mac} values with respect to the~\acrshort{fe} model modes were selected, resulting in a set of nine modes. These nine modes served as a reference for selecting the corresponding modes from the~\acrshort{ssi} results for the damaged-state measurements. The matching was performed using the same~\acrshort{mac}-based approach, ensuring consistency in the modal datasets obtained for the undamaged and damaged states.

    \cref{table_selected_modes_freq_mac} shows a comparison of the eigenfrequencies and the~\acrshort{mac} values between the eigenmodes from the damage states and the corresponding eigenmodes from the undamaged reference state. It is observed that the eigenfrequencies decrease with the progression of damage. The only exception is the fourth mode which shows $\approx 1.3\%$ increase in frequency after the $\SI{60}{\kilo\newton}$ loading stage. This can be attributed to experimental uncertainties. 
    
\begin{figure}[h]
        \centering 
        \includegraphics[width=\textwidth]{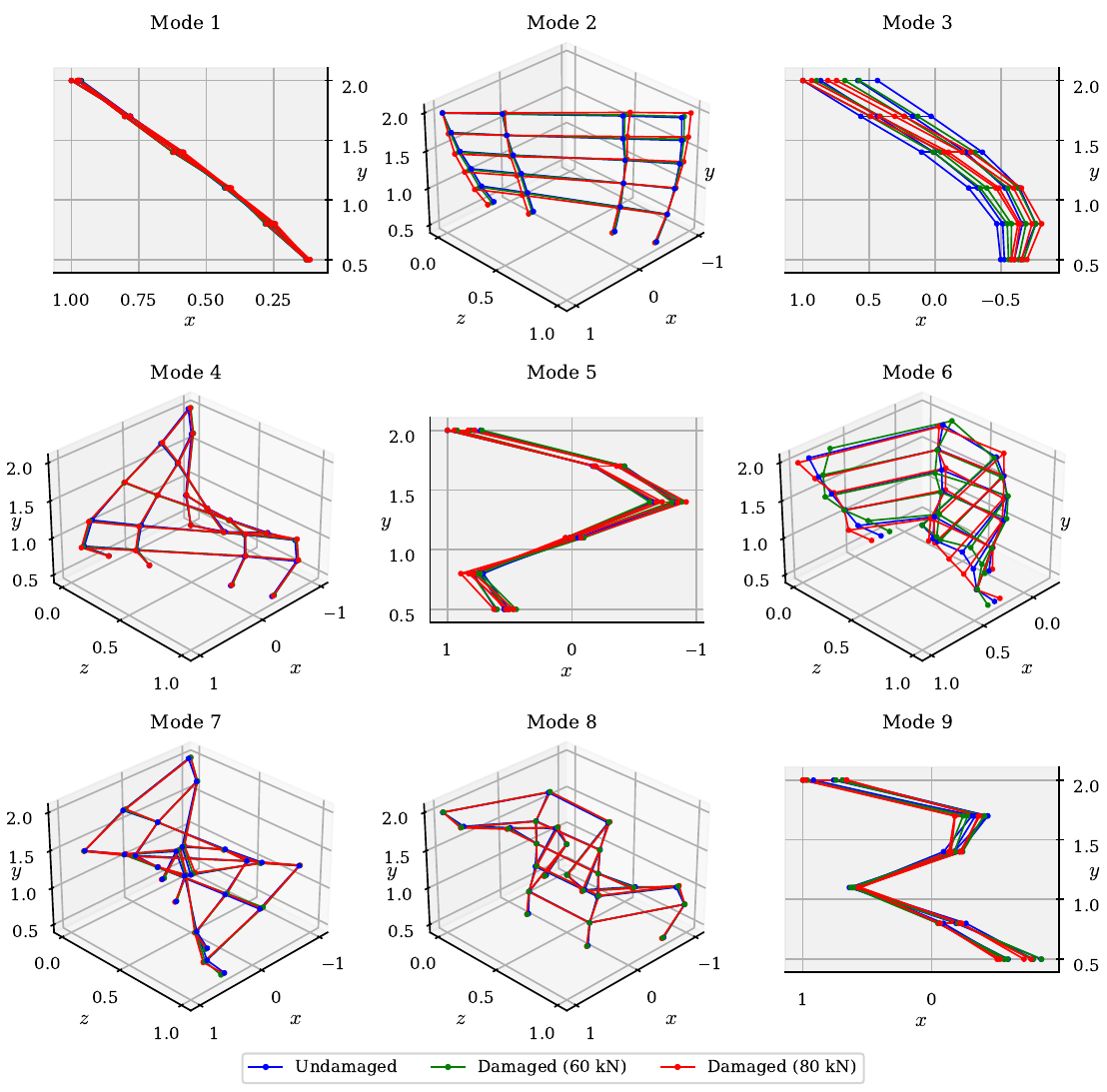}
        \caption{Comparison of the measured mode shapes of the undamaged reference state (blue) and the two damaged states (green and red). The mode shapes are plotted for the $24$ sensor locations.}
        \label{fig_matched_mode_shapes_comparison}
    \end{figure}

    \cref{table_selected_modes_freq_mac} also lists the~\acrshort{mac} values for pairs of matched mode shapes in the damaged and undamaged states. It is observed that the mode shapes do not deviate substantially from their counterparts in the undamaged reference state. Specifically, the MAC value for the first mode remains $1$ when rounded to four decimal places. The~\cref{fig_matched_mode_shapes_comparison} shows the experimental mode shapes for the undamaged reference state and the two damaged states, presenting the changes in the mode shapes due to the progression of damage. The mode $1$ corresponds to the fundamental bending mode about the z-axis. We observe that the second bending mode about the z-axis, mode $3$, is not a pure bending mode. There is a twist about the y-axis which is indicative of a torsional component, which makes it a mixed mode. A possible explanation for this could be the presence of imperfect Dirichlet boundary conditions. The modes $5 \text{ and } 9$ showcase predominant bending about the $z$-axis and weak quasi-symmetric bending about the $y$-axis. The modes $2, 4, \text{ and } 7$ correspond to the torsional modes about the $y$-axis. The modes $6 \text{ and } 8$ are complex modes that involve bending about the $x$ and $y$-axis simultaneously.
\begin{table}[h]
\centering
\begin{tabular}{cc cc cc}
\toprule
 & \multicolumn{1}{c}{undamaged} & \multicolumn{2}{c}{damaged (60kN)} & \multicolumn{2}{c}{damaged (80kN)} \\
\cmidrule(lr){2-2} \cmidrule(lr){3-4} \cmidrule(lr){5-6}
Mode & f [Hz] & f [Hz] & MAC & f [Hz] & MAC \\
\midrule
1 & 22.52 & 21.87 & 1.0000 & 21.41 & 1.0000 \\
2 & 93.94 & 92.84 & 0.9996 & 90.30 & 0.9955 \\
3 & 105.13 & 101.45 & 0.9944 & 99.39 & 0.9813 \\
4 & 367.39 & 360.46 & 0.9995 & 353.42 & 0.9995 \\
5 & 479.49 & 486.17 & 0.9971 & 466.93 & 0.9964 \\
6 & 619.76 & 616.07 & 0.9916 & 609.88 & 0.9935 \\
7 & 724.77 & 712.40 & 0.9989 & 697.36 & 0.9981 \\
8 & 821.28 & 814.46 & 0.9995 & 804.98 & 0.9987 \\
9 & 896.26 & 854.08 & 0.9985 & 829.67 & 0.9943 \\
\bottomrule
\end{tabular}
\caption{Measured frequencies for the undamaged state and the two loading stages; MAC of the damaged state mode shape with respect to the corresponding undamaged-state mode shape.}
\label{table_selected_modes_freq_mac}
\end{table}
\subsection{Finite Element Model}  
    In the~\acrshort{fe} model, we model the cantilever section of the wall, while the base of the structure is neglected. This is to simplify the model and focus on the region of interest where damage is expected to occur. Thus, the~\acrshort{fe} model has dimensions $(x,y,z)= (0.15,1.8,1)$ (in meters). A rigid connection is applied at one end of the cantilever to simulate the fixed support. The model uses isoparametric $27$-noded hex elements of degree $2$ Lagrange basis. The number of elements in $(x,y,z)$-directions are $(2,9,6)$ respectively.

    The wall is reinforced concrete, but the FE model uses an isotropic and homogeneous linear-elastic material without explicit reinforcement. We use a smeared, equivalent stiffness to account for the reinforcement implicitly. A consequence of this approach is that the identified stiffness field cannot be directly attributed to a failure of the concrete alone, as it represents the combined effect of concrete, reinforcement and cracking.

\subsection{Model calibration using the undamaged state data}\label{sec:results-undamaged-embedded}
    In the first step, our objective is to assess the ability of the~\acrshort{fe} model to reproduce the undamaged-state data, and simultaneously identify the model-form error. Therefore, we use the~\textit{independent calibration approach} described in~\cref{sec_ica} without embedding uncertainty in the model parameters at this stage. Once the characteristics of the model-form error have been established, the parameters to be treated as uncertain will be selected for uncertainty embedding.

    We keep the measurement uncertainty fixed across all studies presented in this article. Specifically, the parameters $\siglneps$ and $\sigphinoise$ are both set to $0.025$. For the frequencies, this translates to a standard deviation of $2.5\%$ of the model-predicted frequency for each mode (see~\cref{eqn:freq-measurement-noise}). For the mode shapes, each component of a measured mode shape is assigned a standard deviation of $0.025$ times the Euclidean norm $\lVert\dataphi\rVert$ of that mode shape (see~\cref{eq:phi-noise}). The prior distributions and the fixed parameters of all the calibrations in this article are summarised in~\cref{tab_priors}.

\begin{table}[h]
\centering
\small
\begin{tabular}{l l l p{0.36\textwidth}}
\toprule
Parameter & Prior / value & Status & Remark \\
\midrule
\multicolumn{4}{l}{\textit{Measurement noise (all configurations)}} \\
$\siglneps$ & $0.025$ & fixed & multiplicative noise on frequencies \\
$\sigphinoise$ & $0.025$ & fixed & relative to $\lVert\dataphi\rVert$; applied component-wise \\
\midrule
\multicolumn{4}{l}{\textbf{Independent calibration}} \\
\multicolumn{4}{l}{\hspace{1em}\textit{\acrfull{grf} $\rfg$ (configurations \cfgIC{} and \cfgICE{})}} \\
\quad$\sigma_g$ & $0.2$ & fixed & point-wise standard deviation of $\rfg$ \\
\quad$l_y$ [\si{\meter}] & see below & fixed & $\rfg$ varies only along the height $y$ \\
\cmidrule(l){1-4}
\multicolumn{4}{l}{\hspace{1em}\textit{No embedding, $\thetavecic$ --- configuration \cfgIC{}}} \\
\quad$\Eprime$ [\si{\giga\pascal}] & $\Lognormal(3.625, 0.15^2)$ & inferred & median of $\Eprime \approx \SI{37.5}{\giga\pascal}$ \\
\quad$\xikl,\ k=1,\dots,\nxi$ & $\N(0,1)$ & inferred & \acrshort{kl} coefficients of $\rfg$ \\
\cmidrule(l){1-4}
\multicolumn{4}{l}{\hspace{1em}\textit{With embedding, $\thetavecice$ --- configuration \cfgICE{}}} \\
\quad$\muEp$ [\si{\giga\pascal}] & $\Lognormal(3.625, 0.15^2)$ & inferred & mean of $\Eprime$ \\
\quad$\siglnEp$ & $\Uniform(0, 0.4)$ & inferred & embedded uncertainty in $\Eprime$ \\
\quad$\xikl,\ k=1,\dots,\nxi$ & $\N(0,1)$ & inferred & \acrshort{kl} coefficients of $\rfg$ \\
\midrule
\multicolumn{4}{l}{\textbf{Reference-informed calibration}, $\thetavecric$ --- configuration \cfgRIC{}} \\
$\alpha$ & $7$ & fixed & decay rate \\
$d_{\max}$ & $0.75$ & fixed & upper bound; $\mathbb{E}[d]\approx0.139$, std $\approx0.132$ \\
$l_y$ [\si{\meter}] & same as $\rfg$ & fixed & $\nzeta=\nxi$ for the same $l_y$ \\
$E_\text{ref}(\pos)$ & \acrshort{map} of $\thetavecice$ & fixed & from the undamaged-state calibration \\
$\zeta_k,\ k=1,\dots,\nzeta$ & $\N(0,1)$ & inferred & \acrshort{kl} coefficients of the damage \acrshort{grf} \\
\bottomrule
\end{tabular}

\vspace{1ex}
\begin{tabular}{l ccc}
\toprule
$l_y$ [\si{\meter}] & $0.6$ & $0.3$ & $0.15$ \\
\midrule
$\nxi$ ($=\nzeta$) & $3$ & $5$ & $8$ \\
\bottomrule
\end{tabular}
\caption{Prior distributions of the inference parameters and fixed parameters for the three calibration configurations \cfgIC{}, \cfgICE{} and \cfgRIC{}. The number of retained \acrshort{kl} modes $\nxi$ depends on the correlation length $l_y$, with the truncation chosen to capture $\ge 95\%$ of the field variance (lower table).}
\label{tab_priors}
\end{table}

\subsubsection{Identifying the model-form error}\label{sec_calibration_wo_embedding}
    In this section, we use the Young's modulus field formulation from~\cref{eq:E-split} where $\Eprime$ is an unknown deterministic variable and the multiplier $\rff$ is a lognormal random field where $\rfgp$ is the underlying~\acrfull{grf}. The parameter definitions for this study are summarised as configuration~\cfgIC{} in~\cref{tab_priors}.
    We briefly elaborate on some of those parameters and reiterate some assumptions. The prior on $\Eprime$ corresponds to a median value of approximately $\SI{37.5}{\giga\pascal}$, which is close to the Eurocode defined Young's modulus of $\SI{32.837} {\giga\pascal}$ for unreinforced concrete of grade $\text{C}30/37$. $\sigma_g$ is fixed to $0.2$ which corresponds approximately to the same ($\approx 0.202$) point-wise standard deviation of the unit-mean lognormal field $\rff$. We assume that the Young's modulus field varies only along the height $y$ of the wall with the correlation length $l_y$ for $\rfgp$ set to $\SI{0.3}{\meter}$. Accordingly, the identified fields are written as functions of $y$ in the following, e.g.,~$E(y)$.
    
    We obtain the MAP estimate of the inference parameters using Nelder-Mead optimisation. Due to different scales of the parameters, optimisation is performed on the prior-standardised coordinates. In other words, each parameter is transformed to have zero mean and unit variance according to its prior before optimisation.

    The model is calibrated using the undamaged state data i.e., $9$ modal pairs. This data is referred to as $\fdataref$ where 
    \begin{equation} 
        \fdataref := \{(\datafreq, \dataphi) \mid j \in \{1, \dots, 9\} \text{ where } \hat{\eigfreq}_1 < \hat{\eigfreq}_2 < \dots < \hat{\eigfreq}_9 \}.
    \end{equation}
    
\begin{table}[h]
\centering
\begin{tabular}{rrrrr}
\toprule
 & \multicolumn{2}{c}{$\fdataref$} & \multicolumn{2}{c}{$\sdataref$} \\
\cmidrule(lr){2-3}\cmidrule(lr){4-5}
Mode & $f$ error [\%] & MAC & $f$ error [\%] & MAC \\
\midrule
1 & +11.5 & 0.9967 &  &  \\
2 & +9.7 & 0.9808 &  &  \\
3 & +46.1 & 0.8788 &  &  \\
4 & -9.6 & 0.9955 & +0.6 & 0.9977 \\
5 & -6.4 & 0.9951 & +1.9 & 0.9986 \\
6 & -8.5 & 0.9976 & -0.6 & 0.9974 \\
7 & -14.4 & 0.9779 & -5.0 & 0.9897 \\
8 & -7.7 & 0.9979 & +0.6 & 0.9958 \\
9 & -7.5 & 0.9953 & +2.3 & 0.9972 \\
\bottomrule
\end{tabular}
\caption{Model prediction at the MAP estimate compared with the modal data. For each mode, $f$ error is the relative error in percentage between the model predicted frequency and the measured frequency, and MAC is estimated between the corresponding model-predicted and measured mode shapes. $\fdataref$ denotes the full dataset and $\sdataref$ denotes the high-frequency data subset used for comparison.}
\label{tab_map_forward_prediction_202_401}
\end{table}

    \begin{figure}[h]
        \centering
        \begin{subfigure}[b]{0.8\textwidth}
            \centering
            \includegraphics{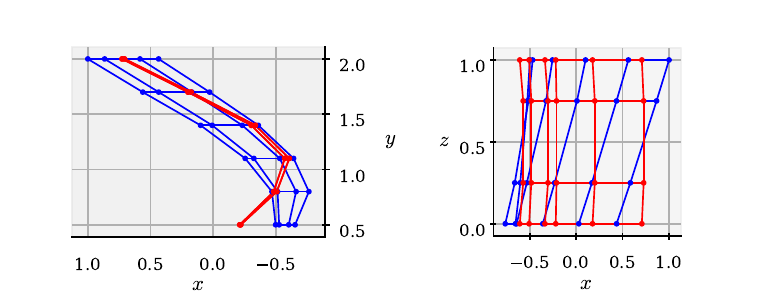}
            \caption{Mode $3$}
            \label{fig_map_mode_shape_201_mode3}
        \end{subfigure}
        \begin{subfigure}[b]{0.8\textwidth}
            \centering
            \includegraphics{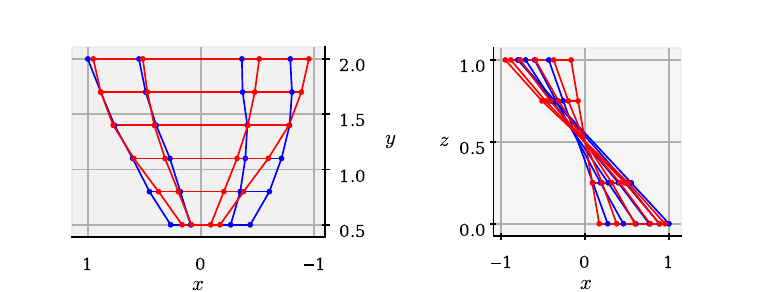}
            \caption{Mode $2$}
            \label{fig_map_mode_shape_201_mode2}
        \end{subfigure}
        \caption{Measured mode shapes (blue) of the undamaged reference state compared with the mode shapes of the model at the MAP estimate (red), shown in the front (left) and top (right) views.}
        \label{fig_map_mode_shapes_201}
    \end{figure}

    \cref{tab_map_forward_prediction_202_401} lists the~\acrshort{fe} model predictions at the~\acrshort{map} estimate compared with the modal data~$\fdataref$. It is observed that the maximum relative error in frequency and the~\acrshort{mac} mismatch is exhibited for the third mode.~\cref{fig_map_mode_shape_201_mode3} compares the measured and the model-predicted mode shapes for this mode. The model response shows the second bending mode compared to the mixed mode (bending with asymmetric torsion) observed in the data. As discussed in~\cref{subsec_experimental_setup_and_data}, this could be possibly due to the imperfect Dirichlet boundary conditions. As the~\acrshort{fe} model assumes a perfectly rigid boundary conditions, this might have introduced error in the model-form. Furthermore,~\cref{fig_map_mode_shape_201_mode2} reveals some asymmetry in the torsional deformation about the $y$-axis in the first torsional mode, which is absent from the model-predicted mode shape. Also, the edge at $z=1$ in the experimental mode appears to be stiffer in torsion compared to the same edge in the third mode. This behaviour makes it difficult to speculate the torsional stiffness distribution that might be present in the actual structure. This in combination with the epistemic uncertainty about the boundary conditions hinder the improvement in the model-form. 
    
    Looking at the relative error in frequencies for the undamaged reference state data $\fdataref$ in~\cref{tab_map_forward_prediction_202_401}, it is observed that the first three lower-order frequencies exhibit positive relative errors, while the remaining frequencies show negative relative errors. As an increase or decrease in $\Eprime$ will affect all frequencies in the same direction (either all increase or all decrease), a single $\Eprime$ value cannot simultaneously reduce the errors for both groups of frequencies.
    We counter this error in the model-form by redefining $\Eprime$ as a random variable. This transforms the deterministic~\acrshort{fe} model to a stochastic model whose inference parameters set now includes the hyperparameters of the distribution of $\Eprime$ along with the other model parameters (see~\cref{eq_inference_parameters_ica_embedding}). A single instance of parameter values produces a stochastic model response that can represent the frequencies observed in the dataset while simultaneously assigning a measure of uncertainty to them. Thus, the reformulation of $\Eprime$ as a random variable allows the model to represent the uncertainty in its predictions due to the model-form error. In~\cref{sec_embedded_uncertainty_undamaged_state}, we present the calibration results obtained using the embedded-parameter formulation.

    \paragraph{Calibration using the high-frequency subset}~\\
    We observed that model-form error limits the model's ability to simultaneously represent lower- and higher-order modal frequencies. Previous research~\citep{Farrar1999} suggests that higher-order modes are more sensitive to local changes in stiffness than lower-order modes. Since one of our objectives is to identify local damage from modal data, using higher-order modes alone may support in damage identification. Therefore, we also calibrate the model using only a subset of higher-frequency modal data to investigate its influence on the calibration results. In this section, we compare the predictive performance of the~\acrshort{fe} model on the subset data with that on the full dataset. In the subsequent sections, we will also compare the stiffness distribution results for calibrations based on the full dataset and the high-frequency subset. 
    The subset of the dataset excluding the first three modes, focusing on the higher frequency components is defined as:
    \begin{equation} 
        \sdataref := \fdataref \setminus   \{ (\hat{\eigfreq}_1, \hat{\bm{\phi}}_1), (\hat{\eigfreq}_2, \hat{\bm{\phi}}_2), (\hat{\eigfreq}_3, \hat{\bm{\phi}}_3) \}.
    \end{equation}
    For the current study, we use the parameter configuration~\cfgIC{} from~\cref{tab_priors}. The correlation length $l_y$ is set to~\SI{0.3}{\meter}, same as for the full dataset calibration. The predictive results at the MAP estimate for this calibration are listed in~\cref{tab_map_forward_prediction_202_401}. In comparison to the full dataset, the model's predictive performance on the subset data is better. The maximum error of $5 \%$ is observed for the seventh mode which is a higher-order torsional mode.

\subsubsection{Representing model-form error through embedded parameter uncertainty}\label{sec_embedded_uncertainty_undamaged_state}
    In~\cref{sec_calibration_wo_embedding}, we established that, due to model-form error, a single value of $\Eprime$ cannot simultaneously reduce the relative errors in the lower- and higher-order modal frequencies. To account for this limitation, we reformulated $\Eprime$ as a random variable, thereby transforming the deterministic~\acrshort{fe} model response into a stochastic one. We repeat the calibration using both the full dataset $\fdataref$ and the high-frequency subset $\sdataref$, and compare the inference results. For this purpose, we retain the Young's modulus field formulation introduced for the~\textit{independent calibration approach} in~\cref{sec_ica}. The new set of inference parameters (see ~\cref{eq_inference_parameters_ica_embedding}), now includes the parameters describing the probability distribution of $\Eprime$, in addition to the parameters $\xikl$ describing the spatial variability of the stiffness field.    
    \paragraph{Calibration using the full dataset}~\\
    For this study, we use the parameter configuration~\cfgICE{} given in~\cref{tab_priors}. The correlation length $l_y$ is set to $\SI{0.3}{\meter}$. Using the Nelder-Mead optimisation method, we obtain the~\acrshort{map} estimate of the inference parameters, which is reported in~\cref{tab_map_theta_D_Ds}. From the values of $\mu_{\Eprime}, \siglnEp$ values, the~\acrfull{cv} of the parameter $\Eprime$ is computed to be approximately $37 \%$. The likelihood formulation in~\cref{eq:wu-loglik} provides insight into this inflated uncertainty of $\Eprime$. We established in the~\cref{sec_calibration_wo_embedding} that the model-form error prevents the model from accurately representing the data. An increased $\siglnEp$ improves the likelihood of the frequency measurements which the model would otherwise struggle to match on account of the model-form error.
    \begin{table}[h]
        \centering
        \begin{tabular}{l rr}
            \toprule
            Parameter & $\fdataref$ ($9$ modes) & $\sdataref$ ($6$ modes) \\
            \midrule
            $\mu_{\Eprime}$ [\si{\giga\pascal}] & $35.878$ & $40.337$ \\
            $\siglnEp$ & $0.358$ & $7.2\times10^{-6}$ \\
            $\xi_1$ & $0.409$ & $0.363$ \\
            $\xi_2$ & $-0.715$ & $-0.344$ \\
            $\xi_3$ & $-0.969$ & $0.024$ \\
            $\xi_4$ & $-0.209$ & $-0.577$ \\
            $\xi_5$ & $-0.438$ & $0.222$ \\
            \bottomrule
        \end{tabular}
        \caption{MAP estimates of the inference parameters in the~\acrshort{fe} model with embedded parameter uncertainty, calibrated against the full undamaged-state dataset $\fdataref$ and the high-frequency subset $\sdataref$, with correlation length $l_y=\SI{0.3}{\meter}$.}
        \label{tab_map_theta_D_Ds}
    \end{table}

\begin{figure}[h]
        \centering
        \begin{subfigure}[b]{0.48\textwidth}
            \centering
            \includegraphics{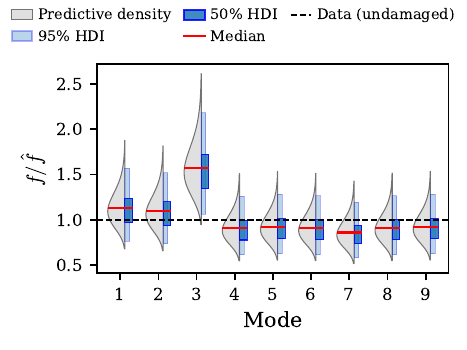}
            \caption{}
            \label{fig_map_predictive_ud_D}
        \end{subfigure}\hfill
        \begin{subfigure}[b]{0.48\textwidth}
            \centering 
            \includegraphics{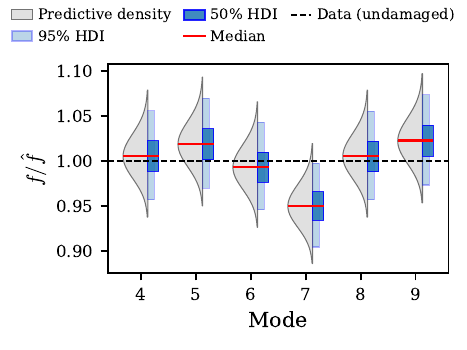}
            \caption{}
            \label{fig_map_predictive_ud_Ds}
        \end{subfigure}
        \caption{The predictive distributions of frequencies obtained from the~\acrshort{fe} model at the~\acrshort{map} estimate scaled with the corresponding measured frequencies with the correlation length $l_y=\SI{0.3}{\meter}$. The calibration data used in (a) is the full dataset $\fdataref$ and in (b) is the high-frequency subset $\sdataref$.}
    \end{figure}

    \cref{fig_map_predictive_ud_D} shows the model's predictive performance at the~\acrshort{map} estimate. Due to the embedded-parameter formulation, the model response is stochastic and therefore, predictions at the~\acrshort{map} estimate are probability distributions rather than deterministic values. The distribution of each modal frequency is normalised by the corresponding measured frequency.
    We observe that all the measured frequencies except for the third mode lie within the $95\%$~\acrfull{hdi} of the predictive distribution. The model-form error identified previously is clearly reflected in the low predictive probability density observed for the third modal frequency. It is worth noting that the predictive distributions obtained by embedding uncertainty in $\Eprime$ are robust, in that their spread does not collapse as more data points are used for calibration. This prevents the model from becoming overconfident in potentially incorrect predictions, a phenomenon observed in standard Bayesian approaches that do not account for model-form error~\citep{Kleijn2012,Sargsyan2019}.
\begin{table}[h]
\centering
\begin{tabular}{rrrrr}
\toprule
 & \multicolumn{2}{c}{$\fdataref$} & \multicolumn{2}{c}{$\sdataref$} \\
\cmidrule(lr){2-3}\cmidrule(lr){4-5}
Mode & $f$ error [\%] & MAC & $f$ error [\%] & MAC \\
\midrule
1 & +12.9 & 0.9958 &  &  \\
2 & +9.3 & 0.9813 &  &  \\
3 & +57.2 & 0.8777 &  &  \\
4 & -9.2 & 0.9975 & +0.6 & 0.9977 \\
5 & -7.7 & 0.9978 & +1.9 & 0.9986 \\
6 & -9.0 & 0.9968 & -0.6 & 0.9974 \\
7 & -14.1 & 0.9832 & -5.0 & 0.9897 \\
8 & -8.8 & 0.9980 & +0.6 & 0.9958 \\
9 & -7.6 & 0.9972 & +2.3 & 0.9972 \\
\bottomrule
\end{tabular}
\caption{Model prediction at the MAP estimate for the undamaged state and the correlation length $l_y=\SI{0.3}{\meter}$ compared with the modal data. For each mode, $f$ error is the relative error in percentage between the median of the model predicted frequency and the measured frequency, and MAC is estimated between the corresponding model-predicted and measured mode shapes. $\fdataref$ denotes the full dataset and $\sdataref$ denotes the high-frequency data subset used for comparison.}
\label{tab_map_forward_predictive_iqr_611_511}
\end{table}

    \cref{tab_map_forward_predictive_iqr_611_511} summarises the~\cref{fig_map_predictive_ud_D} numerically. As the independent normal likelihood in~\cref{eq:wu-loglik} optimises the mean of the logspace frequencies and median of a lognormal distribution is given by the exponent of the mean in the logspace, the relative error with respect to the measured frequencies is evaluated using the median values of the model-predicted frequencies. The relative error is the maximum for the third mode. Compared with the frequency error values obtained in the non-embedding setting for the dataset $\fdataref$ (see~\cref{tab_map_forward_prediction_202_401}), we observe an increase in the errors for the first three frequencies and a decrease for the remaining frequencies. This behaviour can be attributed to the additional variance introduced by the embedded formulation~\cref{eq:wu-moments,eq:wu-loglik}, which reduces the overall influence of the frequency observations in the likelihood. More generally, this mechanism can help prevent overfitting by reducing the influence of observations that the model cannot adequately represent.
       
    The MAC values are scalar at the~\acrshort{map} estimate, as the uncertainty in $\Eprime$, which is a global stiffness scaling factor, does not modify the mode shapes. Under the assumed mode-shape noise model, $\mathrm{MAC}=0.8777$ for the third mode corresponds a root-mean-square deviation of about $2.9 \sigma_{\phi,3}$ (see~\cref{eq:phi-noise}) per component. To avoid overfitting to the measured mode shape and to obtain reliable uncertainty estimates for the predicted mode shapes, model-form error in the mode shapes should also be accounted for within the embedded uncertainty formulation. However, addressing this aspect is beyond the scope of the present work.

    \paragraph{Calibration using the high-frequency subset}
    We adopt the parameter configuration~\cfgICE{} specified in~\cref{tab_priors}, with a correlation length of $l_y = \SI{0.3}{\meter}$, and calibrate the model against the high-frequency subset $\sdataref$. The resulting~\acrshort{map} estimates of the inference parameters are reported in~\cref{tab_map_theta_D_Ds}. Notably, the estimated value of $\siglnEp$ is approximately zero. This indicates that the assumed multiplicative measurement noise of $2.5\%$ is sufficient to account for the model-data mismatch in this subset. Introducing additional uncertainty in $\Eprime$ would therefore reduce the likelihood. This outcome is consistent with the results from the calibration without embedded parameter uncertainty, discussed in~\cref{sec_calibration_wo_embedding}, which showed that the model already provides a good fit to the high-frequency subset. Additionally, the prior $\siglnEp \sim \Uniform(0, 0.4)$ assigns equal probability density to all values within its support. A prior that places greater probability density on particular regions of the parameter domain could yield a different~\acrshort{map} estimate.

    The predictive distributions of the frequencies at the~\acrshort{map} estimate, normalised by their corresponding measured values, are shown in~\cref{fig_map_predictive_ud_Ds}. Due to the absence of additional embedded uncertainty in $\Eprime$, the observed uncertainty corresponds to the prescribed measurement noise. The $95 \%$~\acrshort{hdi} covers all measured modal frequencies except the seventh. A comparison of the predictive distributions in~\cref{fig_map_predictive_ud_D,fig_map_predictive_ud_Ds} reveals that those obtained for the high-frequency subset are narrower while still adequately covering the measured frequencies. This indicates that the model represents the high-frequency subset more accurately than the full dataset. The~\cref{tab_map_forward_predictive_iqr_611_511} reports the errors between the median model predictions and the measured frequencies. As expected, these values are identical to those reported in~\cref{tab_map_forward_prediction_202_401} for the dataset $\sdataref$, on account of $\siglnEp$ being approximately zero.

    We emphasise that the measurement noise level was assumed a priori in this analysis. Consequently, the estimate $\siglnEp \approx 0$ should not be interpreted as evidence for the absence of model-form error in the high-frequency subset. Rather, it indicates that, given the assumed measurement noise level, no additional uncertainty from parameter embedding is required to improve the model-data fit. Jointly estimating the measurement noise level and the variance associated with parameter embedding is challenging due to identifiability issues, and the resulting estimates may be strongly influenced by the choice of priors. Therefore, whenever possible, the measurement noise level should be specified independently, for instance, based on manufacturer-provided measurement accuracy or repeated measurements.

    \subsubsection{Sensitivity of the Young's modulus field to the correlation length}~\label{sec_effect_of_l_y}
    In this section, we aim to predict the~\acrfull{qoi}, namely, the spatial distribution of the Young's modulus in the undamaged state, using a calibrated~\acrshort{fe} model. As discussed in~\cref{sec_grf}, the correlation length controls the spatial smoothness of the~\acrfull{grf}, i.e., larger values lead to smoother spatial variations, whereas smaller values allow for more pronounced local variations. Consequently, the choice of correlation length can influence the spatial variability of the identified Young's modulus field and, in turn, the resulting predictions. It is therefore important to assess the sensitivity of the identified field to this choice and to examine whether its spatial distribution remains consistent across different correlation lengths. To this end, we investigate the effect of varying the correlation length on the identified Young's modulus field.
    
    We consider three values of the correlation length $l_y$: \SIlist{0.6;0.3;0.15}{\meter}, and perform a separate model calibration for each. An important consideration is that smaller correlation lengths increase the dimensionality of the inference parameter space, potentially giving rise to the curse of dimensionality, whereby more data are required to reliably infer the parameters. We use the parameter configuration~\cfgICE{} from~\cref{tab_priors} and obtain the~\acrshort{map} estimates for all six combinations of the two datasets, $\fdataref$ and $\sdataref$, and the three correlation lengths.
    \begin{figure}[h]
        \centering
        \begin{subfigure}[b]{0.48\textwidth}
            \centering
            \includegraphics[width=\textwidth]{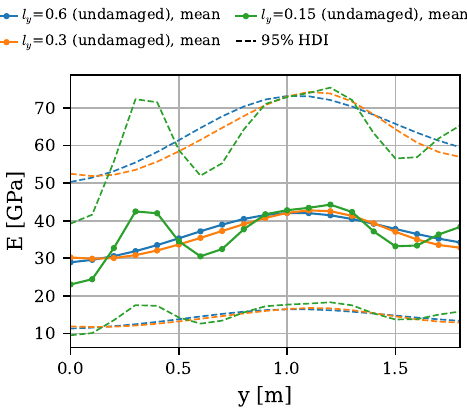}
            \caption{}
            \label{fig_map_efield_comparison_ud_D}
        \end{subfigure}\hfill
        \begin{subfigure}[b]{0.48\textwidth}
            \centering 
            \includegraphics[width=\textwidth]{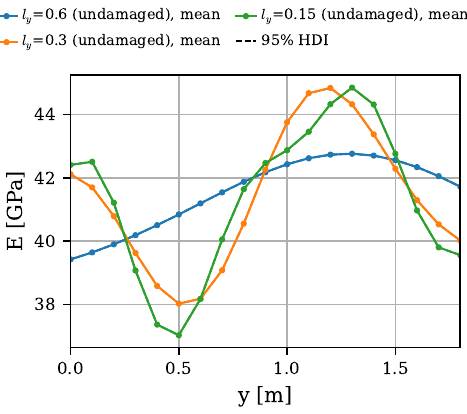}
            \caption{}
            \label{fig_map_efield_comparison_ud_Ds}
        \end{subfigure}
        \caption{\acrshort{map} estimate of the identified Young's modulus field $E(y)$ along the wall height for the undamaged state and correlation lengths $l_y=\SIlist{0.6;0.3;0.15}{\meter}$, calibrated against (a) the full dataset $\fdataref$ and (b) the high-frequency subset $\sdataref$. The dispersion of the fields depends on the inferred uncertainty in $\Eprime$.}
    \end{figure}
    \cref{fig_map_efield_comparison_ud_D} plots the identified Young's modulus fields at the~\acrshort{map} estimate from models calibrated against dataset $\fdataref$ for different correlation lengths. We observe that the inflated uncertainty in $\Eprime$ due to the model-form error has propagated into the dispersion of the identified Young's modulus field. This is a key advantage of the embedded uncertainty representation of model-form error, as it allows the associated uncertainty to be propagated to model predictions of a~\acrshort{qoi}, which is difficult to achieve using the~\acrshort{koh} approach. Further, we observe that the overall trend and shape of the identified field remain consistent across different correlation lengths with the smallest correlation length $l_y = \SI{0.15}{\meter}$ capturing more localised variations.

    \cref{fig_map_efield_comparison_ud_Ds} shows the identified Young's modulus fields at the~\acrshort{map} estimate obtained from models calibrated using dataset $\sdataref$ for different correlation lengths. Since $\siglnEp$ is approximately zero, the identified Young's modulus fields exhibit almost no variability, indicating a high level of certainty in the identified fields. This results from the model's ability to better represent the measurement data for the assumed measurement noise.

    We further observe that the both the Young's modulus field estimates for both the datasets suggest on average a relatively stiffer zone in the middle portion of the wall, i.e., $\approx[0.9, 1.5]$ meters in comparison to the lower and upper portions of the wall. A possible reason for the reduced stiffness near the lower boundary could be the assumption of perfect Dirichlet boundary conditions at the base of the wall, which in reality might be imperfect. This model-form error is then likely absorbed into the identified stiffness values near the base, leading to its apparent reduction. However, the percentage reduction in the Young's modulus near the base relative to the maximum identified stiffness in the middle portion of the wall is smaller for the dataset $\sdataref$ compared to the dataset $\fdataref$.

\subsection{Model calibration using the damaged state data}\label{sec:results-damaged-embedded}
    In this section, we aim to identify damage in the wall while simultaneously assessing the model's predictive performance for the damaged state. To this end, we perform model calibration using two different approaches.

    First, we consider the \textit{independent calibration approach} introduced in~\cref{sec_ica}, in which the embedded-parameter formulation of the Young's modulus field is directly employed to calibrate the model using damaged-state data. In this approach, the Young's modulus field is inferred independently of the reference field identified from the undamaged-state data.

    Second, we consider the \textit{reference-informed calibration approach} introduced in~\cref{sec_rica}. Here, the reference Young's modulus field identified from the undamaged-state data is incorporated into the calibration of the damaged-state model. The reference field is subsequently updated using the damaged-state data to account for the changes in the stiffness distribution due to damage.

\subsubsection{Damage state identification: independent calibration approach}\label{sec_results_damage_identification_ica}
    The~\acrshort{fe} model is calibrated using measurement data from two damage states, corresponding to load levels of $\SI{60}{\kilo\newton}$ and $\SI{80}{\kilo\newton}$. The full measurement datasets associated with these load levels are denoted by $\mathcal{D}_{60}$ and $\mathcal{D}_{80}$, respectively, while their corresponding high-frequency subsets are denoted by $\mathcal{D}^\text{s}_{60}$ and $\mathcal{D}^\text{s}_{80}$. Similar to the identification of the undamaged state, calibration is performed using both the full datasets and their respective high-frequency subsets. We compute the~\acrshort{map} estimates, check the predictive performance, and assess the identified damage fields. The parameter configuration~\cfgICE{} given in~\cref{tab_priors} is used for the analyses.

\begin{figure}[h]
        \centering
        \begin{subfigure}[b]{0.48\textwidth}
            \centering
            \includegraphics[width=\textwidth]{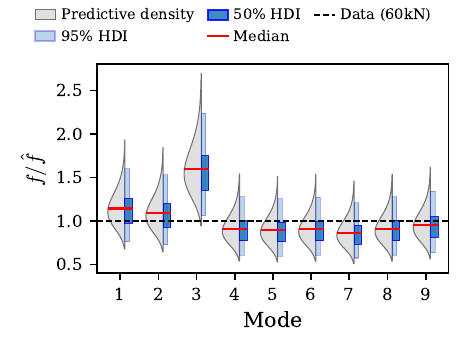}
            \caption{After $\SI{60}{\kilo\newton}$ loading}
        \end{subfigure}\hfill
        \begin{subfigure}[b]{0.48\textwidth}
            \centering
            \includegraphics[width=\textwidth]{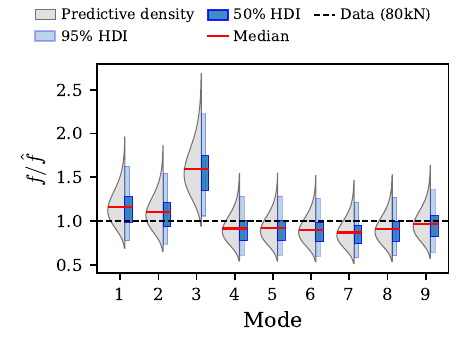}
            \caption{After $\SI{80}{\kilo\newton}$ loading}
        \end{subfigure}
        \caption{MAP-conditional forward predictive distribution of the eigenfrequencies versus measured data ($\mathcal{D}_{60}$ and $\mathcal{D}_{80}$) for the two damage stages, with $l_y=\SI{0.3}{\meter}$.}~\label{fig_damage_datasets_d_map_predictive_ica_ly_large}
    \end{figure}

    \paragraph{Calibration using the full dataset}~\\
    \cref{fig_damage_datasets_d_map_predictive_ica_ly_large} shows the forward predictive distributions at the MAP estimates for the full datasets $\mathcal{D}_{60}$ and $\mathcal{D}_{80}$ with the correlation length $l_y=\SI{0.3}{\meter}$. The predictive distributions encompass the measured frequencies within the $95\%$ \acrshort{hdi} for both damage states, except for the third mode, which lies at the edge of the predictive distributions. As observed for the undamaged state, model-form error limits the model's ability to represent this mode accurately. Nevertheless, the predictive uncertainties obtained here remain robust owing to the embedded representation of model-form error, as discussed in~\cref{sec:discrepancy_modelling}.
    \begin{figure}[h]
        \centering
            \begin{subfigure}[b]{0.48\textwidth}
            \centering 
            \includegraphics[width=\textwidth]{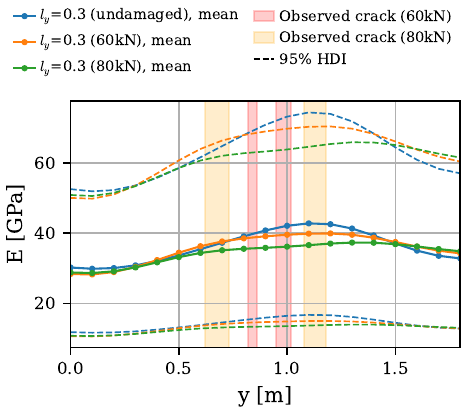}
            \subcaption{}
            \label{fig_damage_datasets_d_map_efield_longer_ly}
        \end{subfigure}\hfill
        \begin{subfigure}[b]{0.48\textwidth}
            \centering
            \includegraphics[width=\textwidth]{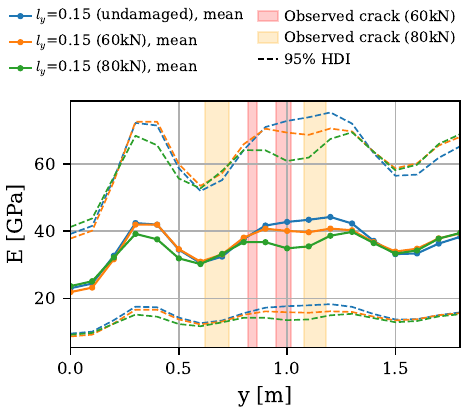}
            \subcaption{}
            \label{fig_damage_datasets_d_map_efield_shorter_ly}
        \end{subfigure}
        \vspace{1em}
        \begin{subfigure}[b]{0.48\textwidth}
            \centering
            \includegraphics[width=\textwidth]{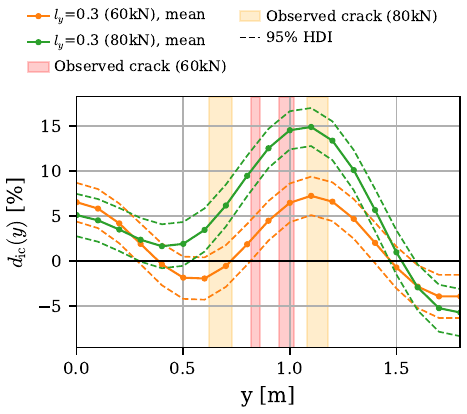}
            \subcaption{}
            \label{fig_damage_datasets_d_map_dfield_longer_ly}
        \end{subfigure}\hfill
        \begin{subfigure}[b]{0.48\textwidth}
            \centering
            \includegraphics[width=\textwidth]{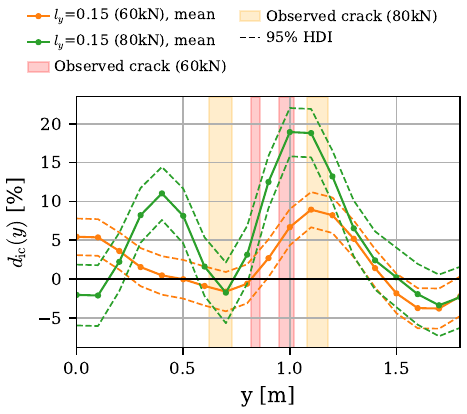}
            \subcaption{}
            \label{fig_damage_datasets_d_map_dfield_shorter_ly}
        \end{subfigure}
        \caption{\acrshort{map} estimate of the identified Young's modulus field for the undamaged state and the two damage stages ($\SI{60}{\kilo\newton}$ and $\SI{80}{\kilo\newton}$), for correlation lengths (a) $l_y=\SI{0.3}{\meter}$ and (b) $l_y=\SI{0.15}{\meter}$. Bottom: corresponding relative damage in percent, assuming a correlation factor of one between $E_\text{ref}(y)$ and $\Eic(y)$, for (c) $l_y=\SI{0.3}{\meter}$ and (d) $l_y=\SI{0.15}{\meter}$.}
    \end{figure}

    \cref{fig_damage_datasets_d_map_efield_longer_ly,fig_damage_datasets_d_map_efield_shorter_ly} show the Young's modulus fields identified for the correlation lengths $l_y$: \SIlist{0.3;0.15}{\meter}. For both the correlation lengths, a decrease in the stiffness is observed in the central section of the wall. This decrease corresponds to the regions where the cracks were observed, which suggests that the model is capturing the stiffness reduction due to damage. However, a slight offset between the identified damage regions and the actual crack locations is apparent. In this regard, we point out that the model assumes a constant stiffness reduction across the wall thickness and width, which may not reflect the actual damage distribution in the volume. This and the other modelling assumptions such as the perfect boundary conditions, the exclusion of damping effects, result in the model-form error and can influence the identified damage field. Further, the cracks are observed on a $2D$ surface. No quantitative information about the crack progression across the volume is available. For $l_y=\SI{0.15}{\meter}$, a reduction of stiffness is also observed around $y\approx\SI{0.4}{\meter}$ for the load case $\SI{80}{\kilo\newton}$ although this region does not correspond to any observed cracks.
    
    We further observe an inconsistent behaviour in the identified Young's modulus field near the boundaries of the wall, e.g., damage state stiffness magnitude being higher than the undamaged-state stiffness in these regions. This could be due to the influence of measurement noise or model-form errors. 

    A~\acrshort{qoi} is the relative change in the stiffness distribution with respect to a reference Young's modulus field, obtained from the calibration using undamaged-state data. This estimate provides a normalised measure of local stiffness reduction and can support the tracking of damage evolution. The relative change, denoted by $\dic(y)$, is computed as follows:
    \begin{equation}
        \dic(y) = 1 - \frac{\Eic\bigl(y;\thetavecice^\text{MAP}(\mathcal{D}_L)\bigr)}{E_\text{ref}(y)}, \qquad L \in \{60, 80\},
        \label{eq_relative_damage_ic}
    \end{equation}
    where $L$ denotes the load level in~\si{\kilo\newton}, and $E_\text{ref}(y)$ is the reference state Young's modulus field from~\cref{eq:E-split}, obtained by calibrating on the undamaged-state dataset of the same type as $\mathcal{D}_L$, i.e., $E_\text{ref}(y) = \Eic(y;\thetavecice^\text{MAP}(\fdataref))$ for the full datasets and $E_\text{ref}(y) = \Eic(y;\thetavecice^\text{MAP}(\sdataref))$ for the high-frequency subsets. $\Eic(y;\thetavecice^\text{MAP}(\mathcal{D}_L))$ is the Young's modulus field for the damaged state. $\dic(y)$ follows the same definition as the damage field $d(\pos)$ of the reference-informed approach in~\cref{sec_rica}, here recovered from two independent calibrations, and is reported in percent in the figures. We obtain these fields at the~\acrshort{map} estimate, where they are rank one with the parameter $\Eprime$ resulting in the field's randomness. For computing $\dic(y)$, the correlation factor between the fields $E_\text{ref}(y)$ and $\Eic(y)$ is required, which is unknown. However, it is safe to assume that the fields are correlated due to the underlying physical relationship between the undamaged and damaged states.~\cref{fig_damage_datasets_d_map_dfield_longer_ly,fig_damage_datasets_d_map_dfield_shorter_ly} plots the damage fields under the assumption that the correlation factor between the fields $E_\text{ref}(y)$ and $\Eic(y)$ is one. It is necessary to point out here that for correlation factor less than one, the uncertainty bands for $\dic(y)$ will widen, reflecting the reduced correlation between the fields. The plot also shows the median $\dic(y)$ as it does not depend on the correlation factor, whereas the mean of $\dic(y)$ is a function of the assumed correlation factor between the fields.
    
    \paragraph{Calibration using the high-frequency subset data}~\\
    The~\acrshort{map} estimates of the inference parameters are listed in the~\cref{tab_map_theta_Ds_damage}. In contrast to the undamaged state, where $\siglnEp \approx 0$, a small but non-zero embedded uncertainty is identified for the damaged states. The embedded uncertainty thus grows slightly with the progression of damage, which under the prescribed measurement noise, suggests an increase in the model-form error for the damaged states.
    \begin{table}[h]
        \centering
        \begin{tabular}{l rrr}
            \toprule
            Parameter & $\sdataref$ & $\mathcal{D}^\text{s}_{60}$ & $\mathcal{D}^\text{s}_{80}$ \\
            \midrule
            $\mu_{\Eprime}$ [\si{\giga\pascal}] & $40.337$ & $39.580$ & $38.902$ \\
            $\siglnEp$ & $7.2\times10^{-6}$ & $0.036$ & $0.046$ \\
            $\xi_1$ & $0.363$ & $0.283$ & $-0.007$ \\
            $\xi_2$ & $-0.344$ & $-0.333$ & $-0.300$ \\
            $\xi_3$ & $0.024$ & $0.187$ & $0.513$ \\
            $\xi_4$ & $-0.577$ & $-0.031$ & $-0.080$ \\
            $\xi_5$ & $0.222$ & $-0.014$ & $0.246$ \\
            \bottomrule
        \end{tabular}
        \caption{MAP estimates of the inference parameters for the embedded-parameter model calibrated with the high-frequency subsets of the undamaged state $\sdataref$ and the two damage states $\mathcal{D}^\text{s}_{60}$ and $\mathcal{D}^\text{s}_{80}$, with $l_y=\SI{0.3}{\meter}$ and $\nxi=5$.}
        \label{tab_map_theta_Ds_damage}
    \end{table}

    \begin{figure}[h]
        \centering
        \begin{subfigure}{0.48\textwidth}
            \centering
            \includegraphics[width=\textwidth]{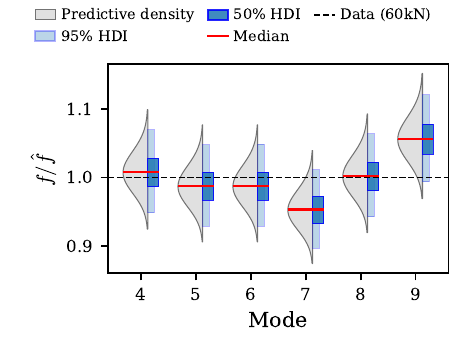}
            \caption{After $\SI{60}{\kilo\newton}$ loading}
        \end{subfigure}\hfill
        \begin{subfigure}{0.48\textwidth}
            \centering
            \includegraphics[width=\textwidth]{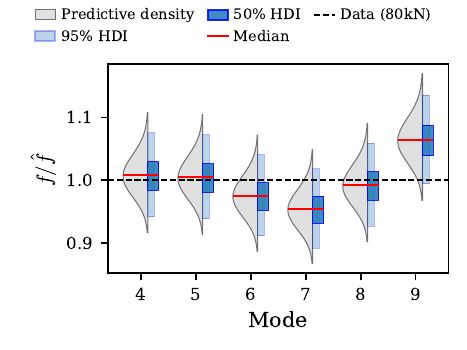}
            \caption{After $\SI{80}{\kilo\newton}$ loading}
        \end{subfigure}
        \caption{MAP-conditional forward predictive of the eigenfrequencies versus measured data, including the measurement noise, for the two damage stages, with $l_y=\SI{0.3}{\meter}$.}~\label{fig_damage_datasets_ds_map_predictive_ica_ly_large}
    \end{figure}
    \cref{fig_damage_datasets_ds_map_predictive_ica_ly_large} plots the predictive distributions for the~\acrshort{fe} models calibrated using the high-frequency data subsets $\mathcal{D}^\text{s}_{60}$ and $\mathcal{D}^\text{s}_{80}$. The correlation length for the~\acrshort{grf} is set to $l_y=\SI{0.3}{\meter}$. For both damage states, all the measured frequencies lie within the $95 \%$~\acrshort{hdi}.
    \begin{figure}[h]
        
        \begin{subfigure}[b]{0.48\textwidth}
            \centering
            \includegraphics[width=\textwidth]{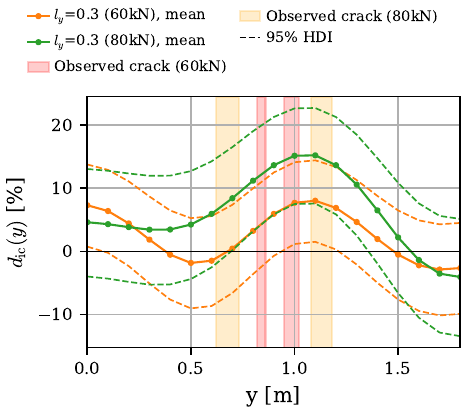}
            \subcaption{}
            ~\label{fig_damage_datasets_ds_map_dfield_longer_ly}
        \end{subfigure}\hfill
        \begin{subfigure}[b]{0.48\textwidth}
            \centering
            \includegraphics[width=\textwidth]{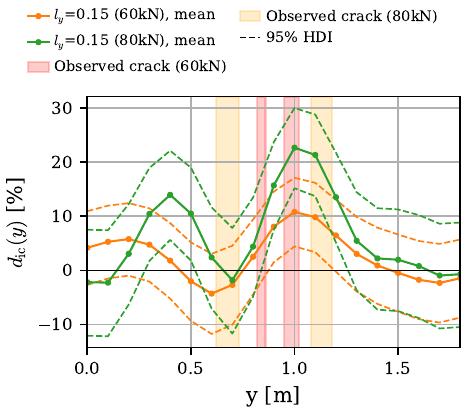}
            \subcaption{}
            ~\label{fig_damage_datasets_ds_map_dfield_shorter_ly}
        \end{subfigure}
        \caption{Relative damage $\dic(y)$ in percent at the~\acrshort{map} estimate for the two damage stages ($\SI{60}{\kilo\newton}$ and $\SI{80}{\kilo\newton}$), obtained from calibrations with the high-frequency subsets $\mathcal{D}^\text{s}_{60}$ and $\mathcal{D}^\text{s}_{80}$ relative to the reference field calibrated with $\sdataref$, for correlation lengths (a) $l_y=\SI{0.3}{\meter}$ and (b) $l_y=\SI{0.15}{\meter}$. A correlation factor of one is assumed between $E_\text{ref}(y)$ and $\Eic(y)$.}~\label{fig_damage_datasets_ds_map_efield}
    \end{figure}

    \cref{fig_damage_datasets_ds_map_dfield_longer_ly,fig_damage_datasets_ds_map_dfield_shorter_ly} show the relative damage fields $\dic(y)$ at the~\acrshort{map} estimate for the two correlation lengths $l_y$: \SIlist{0.3;0.15}{\meter}. They are computed under the assumption that the correlation factor between $E_\text{ref}(y)$ and $\Eic(y)$ is one. However, since the reference field $E_\text{ref}(y)$ is practically deterministic ($\siglnEp \approx 0$) and the embedded uncertainty in the damaged-state fields is small, the assumed correlation factor has only a minor influence on the relative damage estimates in this case, in contrast to the full-dataset calibration. The damage is most pronounced in the regions where cracks were observed, consistent with the reduction of the Young's modulus in these regions. Qualitatively, the plot matches the plots obtained for the full datasets, in the~\cref{fig_damage_datasets_d_map_dfield_longer_ly,fig_damage_datasets_d_map_dfield_shorter_ly}.

\subsubsection{Damage state identification: reference-informed calibration approach}\label{sec_results_damage_identification_rica}
    We use the Young's modulus field formulation described in~\cref{eq:damage-field} and calibrate the~\acrshort{fe} model against the damaged-state datasets $\mathcal{D}_{60}$ and $\mathcal{D}_{80}$. We obtain the~\acrshort{map} estimates, evaluate the predictive performance, and examine the identified damage fields.
    
    We use the parameter configuration~\cfgRIC{} in~\cref{tab_priors}. Setting $\alpha = 7$ and $d_{\max}=0.75$ in~\cref{eq_truncated_exponential_pdf} results in a damage field with a mean of approximately $0.139$ and a standard deviation of approximately $0.132$. This prior allows sufficient flexibility for the damage field $d(\pos)$ to exhibit damage while assigning low probability density to extreme damage values.
    \begin{figure}[h]
        \centering
            \begin{subfigure}{0.48\textwidth}
            \centering 
            \includegraphics[width=\textwidth]{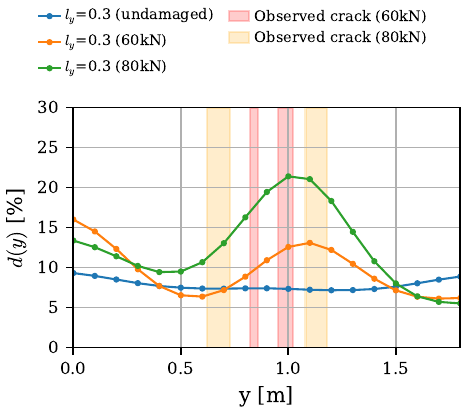}
            \subcaption{}
            \label{fig_damage_datasets_d_rica_map_efield_longer_ly}
        \end{subfigure}\hfill
        \begin{subfigure}{0.48\textwidth}
            \centering
            \includegraphics[width=\textwidth]{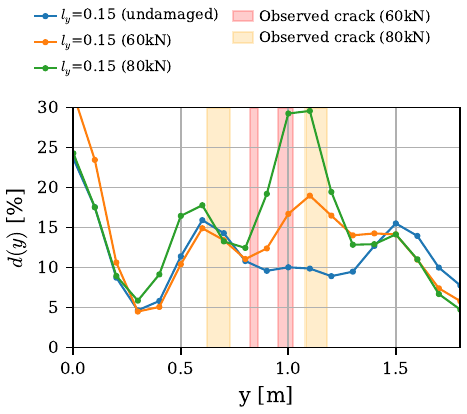}
            \subcaption{}
            \label{fig_damage_datasets_d_rica_map_efield_shorter_ly}
        \end{subfigure}
        \caption{MAP estimate of the damage field $d(y)$ identified with the reference-informed calibration approach (configuration~\cfgRIC{}) using the full datasets $\fdataref$, $\mathcal{D}_{60}$ and $\mathcal{D}_{80}$, for correlation lengths (a) $l_y=\SI{0.3}{\meter}$ and (b) $l_y=\SI{0.15}{\meter}$. The non-zero field obtained for the undamaged state (blue) serves as the baseline against which the damage after $\SI{60}{\kilo\newton}$ and $\SI{80}{\kilo\newton}$ loading is interpreted.
        }~\label{fig_damage_datasets_d_rica_map_efield}
    \end{figure}

    \cref{fig_damage_datasets_d_rica_map_efield_longer_ly,fig_damage_datasets_d_rica_map_efield_shorter_ly} plot the $d(\pos)$ field at the~\acrshort{map} estimate for two correlation lengths $l_y$: \SIlist{0.3;0.15}{\meter}. It should be noted that, $d(\pos)$ is a deterministic field at the~\acrshort{map} estimate. However, the corresponding Young's modulus field still retains the embedded uncertainty from the undamaged state calibration, and is therefore, a random field. 
    In addition to calibrating the~\acrshort{fe} model on the damaged state data $\mathcal{D}_{60}$ and $\mathcal{D}_{80}$, we calibrate it on the undamaged state data $\fdataref$. We observe that the blue curves in~\cref{fig_damage_datasets_d_rica_map_efield_longer_ly,fig_damage_datasets_d_rica_map_efield_shorter_ly}, which represent the damage field $d(\pos)$ for the undamaged state calibration are non-zero fields. This is observed because the Young's modulus field formulation (see~\cref{eq:damage-field}) introduces flexibility in the model to represent the undamaged state data. Although the field $E_\text{ref}(\pos)$ was obtained from calibration on the undamaged state data $\fdataref$, this flexibility can result in a non-zero damage field estimate on (re)calibration with the undamaged state data. 
    
    Further, we point out that a prior that increases the probability density close to zero might penalise the calibrated model to have a non-zero damage field but assuring that $d(\pos)$ becomes zero is difficult for the current Young's modulus field formulation. We suggest using the damaged field obtained from the undamaged state calibration as a baseline for interpreting the damage in the loaded states and argue that this step is crucial to correctly attribute the observed changes in the identified damage field to the actual damage.~\citet{Teughels2005} use a similar Young's modulus field formulation where $d(\pos)$ can take both positive and negative values. They do a deterministic inference directly on the damaged state data without first calibrating $d(\pos)$ on the undamaged state data. We argue that a calibration on the undamaged state data is necessary in this framework too for correct interpretation of the damage in the loaded states.

    The identified damage fields results are qualitatively similar to those in the~\cref{fig_damage_datasets_d_map_dfield_longer_ly,fig_damage_datasets_d_map_dfield_shorter_ly}. Both the plots have peaks near the observed crack locations. As stated earlier, the small offset in the peak locations are likely due to the presence of model-form errors. Same as in the independent calibration approach, the damage field shows inconsistent behaviour, where the lower damage states show higher loss of stiffness in comparison to the higher damage states near the upper boundary and the lower section of the wall.
    \begin{figure}[h]
        \centering
        \begin{subfigure}{0.48\textwidth}
            \centering
            \includegraphics[width=\textwidth]{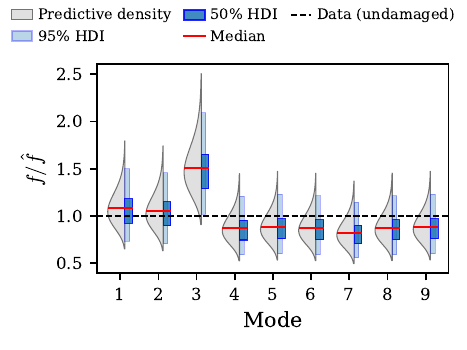}
            \caption{Undamaged state}
            \label{fig_damage_datasets_d_map_predictive_rica_ly_large_0}
        \end{subfigure}\hfill
        \begin{subfigure}{0.48\textwidth}
            \centering
            \includegraphics[width=\textwidth]{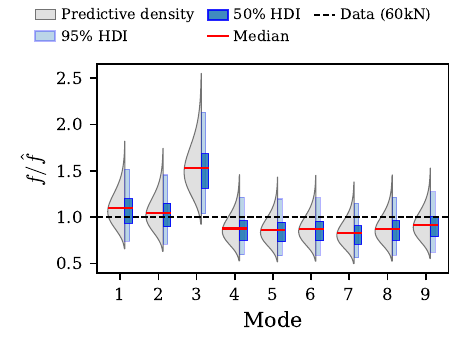}
            \caption{After $\SI{60}{\kilo\newton}$ loading}
            \label{fig_damage_datasets_d_map_predictive_rica_ly_large_60}
        \end{subfigure}

        \vspace{1em}

        \begin{subfigure}{0.48\textwidth}
            \centering
            \includegraphics[width=\textwidth]{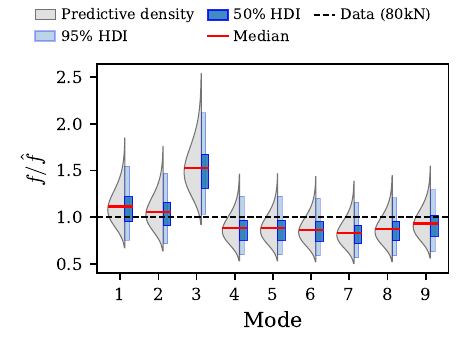}
            \caption{After $\SI{80}{\kilo\newton}$ loading}
            \label{fig_damage_datasets_d_map_predictive_rica_ly_large_80}
        \end{subfigure}
        \caption{MAP-conditional forward predictive of the eigenfrequencies versus measured data, including the measurement noise, for the undamaged state and the two damage stages, with $l_y=\SI{0.3}{\meter}$.}
        \label{fig_damage_datasets_d_map_predictive_rica_ly_large}
    \end{figure}
    
    \cref{fig_damage_datasets_d_map_predictive_rica_ly_large} plots the predictive performance of the calibrated model for the large correlation length $l_y=\SI{0.3}{\meter}$ for calibration done on the undamaged state and the two damage stages ($\SI{60}{\kilo\newton}$ and $\SI{80}{\kilo\newton}$). We observe that the predictive distribution covers all the measurement data. However, the probability density at mode three is low which as stated earlier is the consequence of the model-form error.

    We point out that we do not have a model parameter with embedded-uncertainty when using the reference-informed model calibration approach. Instead, we use the embedded uncertainty in $\Eprime$ from initial calibration with undamaged state data. It is possible that the model suffers from additional model-form errors in the damaged states for e.g., due to added non-linearity in the structural response due to cracks, which are then left unaccounted. Also, to be noted here is that a standard Bayesian calibration would result in posterior estimates for the parameters of $d(\pos)$ to become Dirac as more data is incorporated, potentially underestimating the true uncertainty in the Young's modulus field. An alternative approach here could be to recalibrate the embedded uncertainty in $\Eprime$ for each damage state to better capture the model-form error.
\section{Conclusions}
\label{sec:conclusions}
    In the presented work, we addressed the problem of modal data-based damage identification using a~\acrshort{fe} model. We used the experimental modal data from a progressively damaged reinforced concrete wall and initially showcased the presence of the model-form error in the~\acrshort{fe} model. Under the assumption of irreducibility of the model-form error due to epistemic uncertainties, we addressed the challenge of making reliable model predictions with a model-form error affected model. The standard Bayesian approach which does not explicitly account for the model-form error is known to shrink the posterior uncertainty and the model predictive uncertainty as more data is used for calibration, resulting in higher confidence on wrong estimates. To circumvent this issue, we employed embedded parameter uncertainty approach to account for the model-form error. We showed that the approach was successful in reflecting the effect of the model-form error on the model predictive uncertainty of modal frequencies. Furthermore, the embedded approach could propagate the model-form uncertainty to the uncertainty in a~\acrshort{qoi}, in our case, the Young's modulus field. These uncertainty estimates remain reliable, in the sense that they will not collapse if more data is used for calibration.

    We used random fields to model the stiffness distribution and showcase the effect of the assumed correlation length on the identified Young's modulus field. We argue that it is necessary to check for the consistency in the Young's modulus field estimate by performing model calibration using several different correlation lengths for a reliable prediction of stiffness distribution. Smaller correlation lengths offer more spatial variability to the field but they also enlarge the inference parameter space and risk encountering the curse of dimensionality.

    We tested two Young's modulus field formulations. In the independent-calibration approach, we performed calibration using data from different damage states without incorporating information from the Young's modulus field identified from the undamaged-state data. The damage regions were largely identified correctly, with some deviations from the observed crack locations and inconsistencies near the domain boundaries, where the estimated stiffness in the damaged state was found to be higher than that in the undamaged state. An important result of this formulation is the inflated uncertainty in the Young's modulus field obtained in the full-dataset calibration scenario. This results from the embedded-parameter formulation propagating the uncertainty associated with model-form errors into the Young's modulus field estimate. We also conclude that the uncertainty in the relative damage field depends on the assumed correlation factor between the MAP estimates of the Young's modulus fields obtained from calibration using the undamaged- and damaged-state data.   

    In the reference-informed calibration approach, we use the Young's modulus field identified from the undamaged-state data as the reference field for calibration with the damage-state data. This approach yielded qualitatively similar results to the independent-calibration approach, with the damage regions being identified reasonably well and some inconsistencies in the damage estimates near the domain boundaries. More importantly, we demonstrated that recalibration using the undamaged-state data yields a non-zero estimate of the damage field. This observation is attributed to the additional flexibility introduced by the multiplicative field formulation. We therefore recommend using the damage field identified through recalibration with the undamaged-state data as a baseline for interpreting the damage fields identified under loaded conditions. We argue that establishing an undamaged-state baseline is equally important for the similar Young's modulus field formulation proposed in a deterministic framework by~\citet{Teughels2005}, to ensure a reliable interpretation of the identified damage.

\bibliographystyle{plainnat}
\bibliography{bibliography}

\end{document}